\documentclass[12pt,reqno]{article}

\usepackage{mathtools}
\usepackage{dirtytalk}
\usepackage{amsmath}
\usepackage{amsfonts}
\usepackage{amssymb}
\usepackage{amsxtra}
\usepackage{amsthm}
\usepackage{graphicx}
\usepackage{caption}
\usepackage{ushort}
\usepackage{color}
\usepackage{hyperref}
\usepackage[parsep]{collref}
\hypersetup{linktocpage=true}
\usepackage{enumitem}
\usepackage{titlesec}
\usepackage{cite}
\usepackage{braket}
\usepackage{flexisym}
\usepackage{dsfont}
\usepackage{titlesec}
\usepackage{romannum}
\usepackage{caption}
\usepackage{subcaption}
\usepackage{mathrsfs}
\usepackage[bottom]{footmisc}

\DeclareMathOperator{\sgn}{sgn}

\DeclareMathOperator{\vol}{vol}

\newcommand{\auth}{K. C. Matthew Cheung and Rahim Leung}

\let\oldabstract\abstract
\let\oldendabstract\endabstract
\makeatletter
\renewenvironment{abstract}
{%
               {\list{}{\addtolength{\leftmargin}{1em} 
                        \listparindent 1.5em%
                        \itemindent    \listparindent%
                        \rightmargin   \leftmargin%
                        \parsep        \z@ \@plus\p@}%
                \item\relax}%
               {\endlist}%
\oldabstract}
{\oldendabstract}
\makeatother

\numberwithin{equation}{subsection}

\let\oldsection\section
\renewcommand{\section}{\renewcommand{\theequation}{\thesection.\arabic{equation}}\oldsection}
\let\oldsubsection\subsection
\renewcommand{\subsection}{\renewcommand{\theequation}{\thesubsection.\arabic{equation}}\oldsubsection}

\titlespacing*{\section}
{0pt}{5.5ex plus 1ex minus .2ex}{4.3ex plus .2ex}
\titlespacing*{\subsection}
{0pt}{5.5ex plus 1ex minus .2ex}{4.3ex plus .2ex}

\begin{document}
\setcounter{page}{0}
\thispagestyle{empty}

\begin{center}  

{\Large {\bf Non-conformal branes wrapped on higher-dimensional orbifolds and their $D=11$ geometrical origins}}   

\vspace{15pt}

\auth

\vspace{7pt}

\end{center} 

\vspace{10pt}

\begin{abstract}
We construct supergravity solutions associated with (i) NS5-branes wrapped on four-dimensional orbifolds and (ii) D6-branes wrapped on orbifolds of dimensions four and six, respectively. For the NS5-brane backgrounds (i), this is done by first constructing a new consistent Kaluza--Klein truncation of the $D=7$ $ISO(4)$-gauged supergravity on a spindle down to a $D = 5$, $\mathcal{N}=2$ supergravity coupled to one vector multiplet. We derive supersymmetric solutions of this theory in which the internal two-dimensional space is either a two-sphere or a spindle. For the D6-brane backgrounds (ii), we start from the known M-theory embedding of D6-branes wrapped on a spindle, and use the underlying Sasaki--Einstein structure to construct consistent truncations to four and six dimensions with vanishing four-form flux. We obtain lower-dimensional solutions which uplift to supersymmetric local products of Minkowski space and Ricci-flat K\"ahler cones over Sasaki--Einstein spaces. A circle reduction preserving the eleven-dimensional Killing spinors gives supersymmetric Type IIA solutions with D6-brane magnetic charge, and the $S^3$ reduction ansatz gives their description in $D=8$ gauged supergravity.

\end{abstract}
\vfill\leftline{}\vfill
\pagebreak

\tableofcontents
\addtocontents{toc}{\protect\setcounter{tocdepth}{3}}
\pagenumbering{arabic}
\setcounter{page}{1}
\setcounter{footnote}{0}

\section{Introduction}\label{introduction}


Since the seminal work of Maldacena and
N\'u\~nez~\cite{Maldacena:2000mw,Maldacena:2000yy}, wrapping branes
on compact supersymmetric cycles in manifolds of special holonomy
has provided a systematic way to construct supergravity solutions
and study their lower-dimensional field theory duals
\cite{Gauntlett:2001ps,Bigazzi:2001aj,Gauntlett:2001ur,Brinne:2000fh,Acharya:2000mu,Gauntlett:2000ng,Nieder:2000kc,Gauntlett:2001jj,Nunez:2001pt,Edelstein:2001pu,Brugues:2002ff, Gomis:2001vg,Edelstein:2002xx,Hernandez:2001bh,Schvellinger:2001ib,Naka:2002jz,Gauntlett:2001qs,Hernandez:2003qe,Bah:2011vv,Anderson:2011cz,Benini:2013cda,Suh:2018tul,Kim:2019fsg}.
On a smooth cycle, the standard topological twist preserves
supersymmetry by using a background \(R\)-symmetry connection to
cancel the relevant part of the spin connection
\cite{Witten:1988ze,Bershadsky:1995qy, Maldacena:2000mw}. More recently, wrapped-brane
constructions have been extended to spindles, which are two-dimensional
orbifolds with two poles of prescribed orbifold weights
\cite{Ferrero:2020laf,Ferrero:2020twa,Boido:2021szx,Ferrero:2021wvk,Hosseini:2021fge,Arav:2022lzo,Couzens:2021rlk,Faedo:2021nub,Ferrero:2021etw,Ferrero:2021ovq,Giri:2021xta,Cheung:2022wpg,Couzens:2022aki,Amariti:2023mpg,Hristov:2023rel,Amariti:2023gcx,Macpherson:2024frt,Bomans:2024mrf,Suh:2022pkg,Ferrero:2024vmz,Boisvert:2024jrl,Arav:2025jee,Arav:2026unc,Bah:2021mzw,Bomans:2023ouw, Cheung:2022ilc, Couzens:2022lvg, Faedo:2022rqx, Faedo:2024upq,Conti:2025rfd,Conti:2026row}.
The global Killing spinor conditions allow two distinct classes, the twist
and the anti-twist, distinguished by their quantised magnetic
fluxes \cite{Ferrero:2021etw}.

The two spindle poles that enter the flux quantisation also organise the computation of holographic observables. The original D3- and M2-brane spindle solutions \cite{Ferrero:2020laf,Ferrero:2020twa} illustrate this connection. In their associated $AdS_3$ and $AdS_2$ uplifts, respectively, Gauntlett--Kim geometry describes the internal space in terms of the \(R\)-symmetry Killing vector and a transverse K\"ahler metric~\cite{Kim:2005ez, Kim:2006qu, Gauntlett:2007ts}. For the D3-brane solution, the spindle rotation lifts to an internal isometry that can mix with the trial \(R\)-symmetry vector. Extremising the GK action fixes this mixing and gives the holographic central charge. The action also decomposes into gravitational blocks associated with the two spindle poles. In the M2-brane example, this construction yields the entropy of the accelerating $AdS_4$ black hole~\cite{Boido:2022iye, Boido:2022mbe}. Equivariant localisation relates supersymmetric observables to global fluxes and fixed-point data of the \(R\)-symmetry action without requiring the explicit local metric \cite{BenettiGenolini:2023kxp, BenettiGenolini:2023ndb, Martelli:2023oqk}.

In this paper, we use spindle backgrounds of NS5- and D6-branes
to construct solutions describing branes wrapped on orbifolds of higher dimension. Starting from the NS5-brane spindle solution in the anti-twist class \cite{Boisvert:2024jrl}, we construct a
consistent truncation of the seven-dimensional theory on the
spindle to five dimensions. The resulting bosonic theory is that
of \(D=5\), \(\mathcal{N}=2\) gauged supergravity coupled to one vector multiplet. We construct a topologically twisted \(S^2\) solution and an anti-twisted spindle solution in this theory. The gauge field that implements the twist also fibres the spindle either over \(S^2\) or another spindle in the uplift, giving local NS5-brane configurations wrapped on four-dimensional orbifolds. In addition, an interesting feature of the double-spindle construction presented here is that both the base and fibre spindles belong to the anti-twist class. This contrasts with the earlier double-spindle solutions associated with M5- and D4-branes, in which the base spindle belongs to the anti-twist class, while the fibre spindle belongs to the twist class \cite{Cheung:2022ilc,Couzens:2022lvg,Faedo:2022rqx}.

For the D6-branes, we build on the spindle solution of
\cite{Ferrero:2024vmz}, whose eleven-dimensional uplift is locally
the product of five-dimensional Minkowski space and the Ricci-flat
K\"ahler cone over a Sasaki--Einstein \(Y^{p,q}\) manifold \cite{Gauntlett:2004yd}. We use
the underlying Sasaki--Einstein structure to construct consistent
Kaluza--Klein truncations to six and four dimensions, retaining the
breathing and squashing modes together with an Abelian gauge field
that gauges the Reeb isometry \cite{Gauntlett:2009zw}. Within the
resulting theories, we construct solutions with the standard
topological twist on one or more two-spheres, as well as spindle
solutions whose magnetic flux lies in the twist class. Their
eleven-dimensional uplifts have vanishing four-form flux and are
locally of the form
\begin{equation}\label{eq:ricci_flat_kahler_cone_structure_in_11d}
  \mathbb{R}^{1,9-d}\times\mathcal{C}(SE_d)\,,
  \qquad d=7\,, \,9\,,
\end{equation}
where \(\mathcal{C}(SE_d)\) is the Ricci-flat K\"ahler cone over
a \(d\)-dimensional Sasaki--Einstein space. As we shall demonstrate in section \ref{sec:d6_branes_wrapped_on_higher_dimensional_orbifolds}, the resulting
$D=11$ geometries can be related locally to existing constructions of higher-dimensional Sasaki--Einstein spaces \cite{Gauntlett:2004hh,Gomis:2001vg}. Our approach thus provides a complementary perspective on these geometries through construction within lower-dimensional gauged supergravities. Moreover, upon reduction along a circle preserving the cone spinors, the solutions admit a supersymmetric Type IIA interpretation in terms of D6-branes wrapping orbifolds of real dimension four and six, subject to the global fibration conditions. This extends
the relation between wrapped D6-branes and eleven-dimensional cone
geometry established in \cite{Ferrero:2024vmz}. Together, the NS5-
and D6-brane constructions complement earlier work on M5- and
D4-branes wrapped on four-dimensional orbifolds
\cite{Cheung:2022ilc, Couzens:2022lvg, Faedo:2022rqx, Faedo:2024upq,Conti:2025rfd,Conti:2026row}. \\

\textit{We dedicate this paper to the memory of our friend and mentor, Kelly Stelle.}

\section{NS5-branes wrapping four-dimensional orbifolds}\label{sec:ns5_branes_wrapped_on_four_dimensional_orbifolds}
\subsection{Review of NS5-branes wrapped on a spindle}\label{sec:ns5_spindle_review}

In this section, we start from the supersymmetric solution of \cite{Boisvert:2024jrl} associated with NS5-branes wrapping a spindle. This solution was constructed using the $U(1)\times U(1)$-invariant sector of the $D=7$ maximal $ISO(4)$-gauged supergravity \cite{Cvetic:2000ah}. This sector comprises of the metric, two real scalars $\lambda_1,\lambda_2$, two Abelian gauge fields $A^{1}_{(1)}$, $A^{2}_{(1)}$ and a three-form $S_{(3)}$ that obeys the Bianchi identity
\begin{equation}
dS_{(3)}=F^1_{(2)}\wedge F^2_{(2)}\,,
\end{equation}
where $F^I_{(2)} = dA^I_{(1)}$ with $I \in \{1,2\}$. The Lagrangian is given by
\begin{equation}
\begin{split}
\mathcal{L}_{(7)}&=\left(R-V_7\right)\vol_7- {5\ast_7}d(\lambda_1+\lambda_2) \wedge d(\lambda_1+\lambda_2) - \ast_7d(\lambda_1-\lambda_2) \wedge d(\lambda_1-\lambda_2) \\
&-\frac{1}{2}e^{-4\lambda_1} {\ast_7 F^{1}_{(2)}} \wedge F^{1}_{(2)}-\frac{1}{2}e^{-4\lambda_2} {\ast_7 F^{2}_{(2)}} \wedge F^{2}_{(2)}-\frac{1}{2}e^{-4\lambda_1-4\lambda_2}{\ast_7 S_{(3)}}\wedge S_{(3)} \,.
\end{split}
\end{equation}
$\ast_7$ and $\vol_7$ are defined by the seven-dimensional Einstein-frame metric $ds_7^2$, and the scalar potential is defined as
\begin{equation}
\begin{split}
V_7 = -4g^2 e^{2\lambda_1+2\lambda_2}\,,
\end{split}
\end{equation}
where $g$ is the gauge coupling constant. This theory admits the following supersymmetric $\mathbb{R}^{1,3}\times \mathbb{R}^{+} \times \Sigma_2$ solution \cite{Boisvert:2024jrl}, which, uplifting to $D=10$, represents NS5-branes wrapped on a spindle:
\begin{equation}
\label{eq:ns5_spindle_seed_in_7d}
\begin{split}
ds_7^2 &= e^{\frac{4g\rho}{5}} H^{1/5} \left[ds^2(\mathbb{R}^{1,3}) + d\rho^2+\frac{dy^2}{4g^2 P} + \frac{P}{H}dz^2 \right]\,,\\
A^I_{(1)} &= p\frac{q_I}{h_I} dz\,,\quad e^{\lambda_I + \frac{g \rho}{5}}  = H^{1/5}\sqrt{\frac{p}{h_I}}\,, \quad S_{(3)} = 0 \,,
\end{split}
\end{equation}
where $\rho >0$, and
\begin{equation}
H=h_1h_2\,,\quad h_I = y+q_I \,,\quad P = p^2 H - y^2 \,.
\end{equation}
We refer readers to \cite{Boisvert:2024jrl} for a detailed analysis of the Killing spinor equations for this solution.

Following \cite{Boisvert:2024jrl}, one can exploit the scaling symmetry of the solution to set $q_1=1/q_2=q$. We restrict ourselves to the branch
\begin{equation}
q>0\,,\qquad 0<p<1\,,
\end{equation}
for which the quadratic polynomial
\begin{equation}
P(y)=p^2(y+q)(y+q^{-1})-y^2\,,
\end{equation}
admits two distinct real roots,
\begin{equation}
y_\pm=
\frac{
p^2(q+q^{-1})
\pm p\sqrt{4+p^2(q-q^{-1})^2}
}{
2(1-p^2)
}\,,
\end{equation}
satisfying
$-\min(q,q^{-1})<y_-<0<y_+\,$ and hence $P>0$, $H>0$ and $h_I>0$ in the interior of the interval $y\in[y_-,y_+]$. To analyse the geometry near the endpoints of this interval, we take $y\rightarrow y_\pm + g^2P'(y_\pm) s_\pm^2$, and the leading metric becomes \(ds_\pm^2+\kappa_\pm^2s_\pm^2dz^2\), where
\begin{equation}
\kappa_\pm=\mp\frac{gP'(y_\pm)}{\sqrt{H(y_\pm)}} \,.
\end{equation}
Allowing for orbifold singularities at the two poles, 
we require the corresponding cone angles to be 
$2\pi/n_\pm$. This fixes the common period of $z$ to be
\begin{equation}
\Delta z=
\frac{2\pi}{n_-\kappa_-}
=\frac{2\pi}{n_+\kappa_+}\,,
\end{equation}
with $n_\pm$ coprime positive integers. The resulting 
two-dimensional orbifold is the spindle 
$\Sigma_2=\mathbb{WCP}^1_{[n_-,n_+]}$. The magnetic fluxes are quantised according to
\begin{equation}
\begin{split}
Q_I
&\equiv\frac{g}{2\pi}\int_{\Sigma_2}F^I_{(2)}=\frac{gp\Delta z}{2\pi}
\left(
\frac{y_-}{h_I(y_-)}
-\frac{y_+}{h_I(y_+)}
\right)
=\frac{\mathfrak{p}_I}{n_-n_+}\,,
\end{split}
\end{equation}
where $\mathfrak{p}_I\in\mathbb{Z}$, and the total $R$-symmetry magnetic flux is
\begin{equation}
Q_R=Q_1+Q_2
=\frac{n_--n_+}{n_-n_+}\,,
\end{equation}
demonstrating that this solution belongs to the anti-twist class. In particular, the integer flux parameters satisfy
\begin{equation}
\mathfrak{p}_1+\mathfrak{p}_2=n_--n_+\,,
\qquad
\mathfrak{p}_1\,,\,\mathfrak{p}_2<0\,.
\end{equation}
For completeness, we may solve the above regularity and flux quantisation conditions to completely determine the parameters of the spindle geometry in terms of the orbifold weights and the quantised magnetic fluxes. This yields
\begin{equation}
\begin{split}
&q=\sqrt{\frac{\mathfrak{p}_2}{\mathfrak{p}_1}}\,,\qquad
p=\frac{\sqrt{\mathfrak{p}_1\mathfrak{p}_2}}
{\sqrt{\mathfrak{p}_1\mathfrak{p}_2+n_-n_+}}\,,\\
&y_-=-\frac{\sqrt{\mathfrak{p}_1\mathfrak{p}_2}}{n_+}\,,
\qquad
y_+=\frac{\sqrt{\mathfrak{p}_1\mathfrak{p}_2}}{n_-}\,,\\
&\Delta z=
\frac{2\pi}{g n_-n_+(n_-+n_+)}
\frac{(\mathfrak{p}_1\mathfrak{p}_2+n_-n_+)^{3/2}}
{\sqrt{\mathfrak{p}_1\mathfrak{p}_2}}\,.
\end{split}
\end{equation}


\subsection{Consistent truncation to five dimensions}\label{sec:truncation_to_5d}
We will use the solution \eqref{eq:ns5_spindle_seed_in_7d} as a guide to construct a consistent truncation of the $D=7$ theory over $\Sigma_2$. Our truncation ansatz is
\begin{equation}
\label{eq:ns5_truncation_ansatz}
\begin{split}
ds_7^2 &= H^{1/5} \left[e^{-4\varphi/5} d{s}^2_5+e^{6\varphi/5} \left(\frac{dy^2}{4g^2 P} + \frac{P}{H}\left(dz+\frac{1}{p}A_{(1)}\right)^2\right) \right]\,,\\
A^{1}_{(1)} &= p\left(\frac{ q_1}{h_1}-1\right) \left(dz+\frac{1}{p}A_{(1)}\right)\,,\\
A^{2}_{(1)} &= p\left(\frac{q_2}{h_2}-1\right) \left(dz+\frac{1}{p}A_{(1)}\right)\,,\\
S_{(3)}&= \, -p\frac{P}{H} F_{(2)} \wedge \left(dz+\frac{1}{p}A_{(1)}\right) + p^2 e^{-4\varphi}{{\ast_5 G_{(2)}}}\,,\\
e^{\lambda_I }  &= e^{-3 \varphi/10} H^{1/5}\sqrt{\frac{p}{h_I}}\,.
\end{split}
\end{equation}
where $ds^2_5$, $\varphi$, $A_{(1)}$ and $B_{(1)}$ are the metric, scalar field, and one-form gauge fields in $D=5$, and $F_{(2)}=dA_{(1)}$ and $G_{(2)}=dB_{(1)}$. We note that our consistent truncation does not require the use of the scaling symmetry, hence we do not restrict the spindle parameters $q_1$ and $q_2$. Moreover, in contrast to the closely related consistent truncations on constant-curvature Riemann surfaces constructed in \cite{Cheung:2021igt}, our ansatz incorporates the non-trivial warp factor and scalar profiles characteristic of the spindle geometry, while retaining an Abelian gauge field associated with its azimuthal isometry.

Substituting this ansatz into the $D=7$ equations of motion and the Bianchi identity for $S_{(3)}$ yields the following $D=5$ equations
\begin{equation}
\begin{split}
&d\left(e^{2\varphi}{\ast_5}F_{(2)}\right) = F_{(2)}\wedge G_{(2)} \,,\\
&d\left(e^{-4\varphi}{\ast_5}G_{(2)}\right) = F_{(2)}\wedge F_{(2)} \,,
\end{split}
\end{equation}
and
\begin{equation}
\begin{split}
&d{\ast_5}d\varphi - \frac{4}{3}g^2e^{-2\varphi}\vol_5 - \frac{1}{3}e^{2\varphi}{\ast_5}F_{(2)}\wedge F_{(2)} + \frac{1}{3}e^{-4\varphi}{\ast_5}G_{(2)}\wedge G_{(2)} = 0 \,,
\end{split}
\end{equation}
and
\begin{equation}
\begin{split}
R_{\mu\nu}={}&
3\partial_\mu\varphi\partial_\nu\varphi
+\frac13V_5g_{\mu\nu}+e^{2\varphi}
\left(
F_{\mu\rho}F_\nu{}^\rho
-\frac16g_{\mu\nu}F_{\rho\sigma}F^{\rho\sigma}
\right)\\
&+\frac12e^{-4\varphi}
\left(
G_{\mu\rho}G_\nu{}^\rho
-\frac16g_{\mu\nu}G_{\rho\sigma}G^{\rho\sigma}
\right)\,,
\end{split}
\end{equation}
where the scalar potential is
\begin{equation}
V_5 = -4g^2e^{-2\varphi} \,.
\end{equation}
The corresponding $D=5$ Lagrangian is
\begin{equation}\label{eq:5d-lagrangian}
\begin{split}
\mathcal{L}_{(5)} &= (R - V_5)\vol_5 - 3{\ast_5}d\varphi\wedge d\varphi - e^{2\varphi} {\ast_5}F_{(2)}\wedge F_{(2)} \\
&\quad -\frac{1}{2} e^{-4\varphi}{\ast_5}G_{(2)}\wedge G_{(2)} + F_{(2)}\wedge F_{(2)}\wedge B_{(1)}\,,
\end{split}
\end{equation}
where $\ast_5$ and $\vol_5$ are defined by the five-dimensional Einstein-frame metric $ds_5^2$.

Similar to the comment made in \cite{Cheung:2022ilc}, we emphasise that the consistent truncation is a local construction and does not rely on the global regularity or flux quantisation conditions discussed in section \ref{sec:ns5_spindle_review}. In particular, the truncation is valid for more general choices of the spindle parameters $p,q_1,q_2$ and ranges of the coordinate $y$, provided that the truncation ansatz is locally well-defined. In the present work, however, we are interested in restricting these parameters such that the two-dimensional geometry parametrises a spindle with suitably quantised magnetic fluxes. An analogous observation applies to the two consistent truncations constructed in section \ref{sec:d6_branes_wrapped_on_higher_dimensional_orbifolds}.

\subsection{$D = 5$, $\mathcal{N}=2$ Supersymmetry}

The bosonic field content of our truncated $D=5$ theory \eqref{eq:5d-lagrangian} naturally suggests an interpretation in terms of $D=5$, $\mathcal{N}=2$ gauged supergravity coupled to one vector multiplet. To make this identification precise, we recall that the bosonic Lagrangian of such a theory takes the canonical form \cite{Gunaydin:1984ak, Behrndt:1998jd, Behrndt:1998ns, Chamseddine:1999xk, BenettiGenolini:2025icr}
\begin{equation}
\begin{split}
\mathcal{L}_{(5)} ={}&
\left(R-V_5\right)\vol_5
-K(\theta){\ast_5 d\theta}\wedge d\theta
-G_{IJ}(\theta){\ast_5\mathcal{F}^I_{(2)}}\wedge\mathcal{F}^J_{(2)}\\
&-\frac{1}{6}C_{IJK}\,
\mathcal{F}^I_{(2)}\wedge\mathcal{F}^J_{(2)}\wedge\mathcal{A}^K_{(1)} \,,
\end{split}
\end{equation}
where $I,J,K\in\{1,2\}$ and 
$\mathcal{F}^I_{(2)}=d\mathcal{A}^I_{(1)}$. The one-dimensional scalar manifold, parametrised by $\theta$, is described by very special real geometry in terms of the real sections $Y^I$ satisfying the cubic constraint
\begin{equation}
\mathcal{C}(Y^I)\equiv
\frac{1}{6}C_{IJK}Y^IY^JY^K=1\,,
\end{equation}
where $C_{IJK}$ is a constant symmetric tensor. The gauge 
and scalar kinetic terms are determined by the cubic polynomial 
through
\begin{equation}
\begin{split}
&G_{IJ} =
-\frac{1}{2}
\partial_{Y^I}\partial_{Y^J}
\log\mathcal{C}\bigg|_{\mathcal{C}=1}\,,\\
&K(\theta) =
G_{IJ}\partial_\theta Y^I\partial_\theta Y^J\,,
\end{split}
\end{equation}
while the scalar potential is specified by the Fayet--Iliopoulos (FI) gauging parameters $\xi_I$ and reads
\begin{equation}
V_5=\xi_I\xi_J\left(
K^{-1}\partial_\theta Y^I\partial_\theta Y^J
-\frac{4}{3}\,Y^IY^J
\right)\,.
\end{equation}

A straightforward substitution shows that the following identification converts our Lagrangian \eqref{eq:5d-lagrangian} to this canonical form up to a total derivative\footnote{The identification is subject to 
discrete sign ambiguities involving the real sections $Y^I$, 
the Abelian gauge fields $\mathcal{A}^I_{(1)}$ and the FI parameters 
$\xi_I$. In particular, matching the bosonic Lagrangians alone 
does not uniquely fix all the relative sign conventions entering 
the fermionic sector. Here and in what follows, we adopt the 
conventions specified in the main text.}
\begin{equation}
\begin{split}
&Y^1=e^{-\varphi}\,,\qquad
Y^2=e^{2\varphi}\,,\qquad
\theta=\varphi\,,\\
&\mathcal{A}^1_{(1)}=A_{(1)}\,,\qquad
\mathcal{A}^2_{(1)}=-B_{(1)}\,,\\
&\xi_1=2g\,,\qquad
\xi_2=0\,,\qquad
C_{112}=2\,.
\end{split}
\end{equation}

Having established this correspondence between our truncated theory and $D=5$, $\mathcal{N}=2$ gauged supergravity coupled to a single vector multiplet, we may express the 
supersymmetry conditions using the standard language of five-dimensional 
$\mathcal{N}=2$ supergravity. In the conventions adopted above, 
the Killing spinor equations arising from the vanishing of the 
gravitino and gaugino variations, respectively, read
\begin{equation}
\begin{split}
0={}&\left[
\nabla_\mu-igA_\mu
+\frac{1}{3}ge^{-\varphi}\Gamma_\mu
+\frac{i}{24}
\left(2e^\varphi F_{\nu\rho}
-e^{-2\varphi}G_{\nu\rho}\right)
\left(
\Gamma_\mu{}^{\nu\rho}
-4\delta_\mu^\nu\Gamma^\rho
\right)
\right]\epsilon\,,\\
0={}&\left[
-\frac{3i}{2}\partial_\mu\varphi\,\Gamma^\mu
-ig e^{-\varphi}
+\frac{1}{4}
\left(e^\varphi F_{\mu\nu}
+e^{-2\varphi}G_{\mu\nu}\right)
\Gamma^{\mu\nu}
\right]\epsilon\,.
\end{split}
\end{equation}
Here, antisymmetrised products of gamma matrices are
defined with unit weight, in particular $\Gamma_\mu{}^{\nu\rho}=\Gamma_{[\mu}\Gamma^\nu \Gamma^{\rho]}$. In the following, we use these equations to construct supersymmetric solutions of the five-dimensional theory. 

\subsection{Solutions in $D=5$}
\subsubsection{The twisted $S^2$ solution}

We begin by considering a configuration associated with NS5-branes wrapping an orbifold of the form $S^2\ltimes\Sigma_2$, where the spindle $\Sigma_2$ is 
non-trivially fibred over a two-sphere. In this subsection, 
we present the derivation in some detail, as it serves to 
illustrate the general strategy employed in the subsequent 
constructions.

To construct such solutions, we work within the 
five-dimensional theory and seek configurations preserving 
two-dimensional Poincaré invariance and realising a topological 
twist on $S^2$. We note that, of the two Abelian gauge fields 
in the $D=5$ truncated theory, only $A_{(1)}$ participates 
in the gauging of the $R$-symmetry. It is therefore natural to 
implement the topological twist using this gauge field, which 
simultaneously gives rise to a non-trivial fibration of the 
spindle upon uplifting to $D=7$. Motivated by these 
considerations, we can take the following ansatz:
\begin{equation}
\begin{split}
ds_5^2 &= e^{2\varphi(\rho)}
\left[
ds^2(\mathbb{R}^{1,1})+d\rho^2
+\frac{L^2(\rho)}{g^2}ds^2(S^2)
\right]\,,\\
A_{(1)}&=\frac{1}{2g}\omega_{(1)}\,,
\qquad B_{(1)}=0\,,
\end{split}
\end{equation}
where $ds^2(S^2)$ denotes the round metric on the unit 
two-sphere and $\omega_{(1)}$ is the corresponding spin 
connection with $d\omega_{(1)}=\vol(S^2)$.

It is convenient to introduce the orthonormal frame
\begin{equation}
\begin{split}
e^\alpha &= e^\varphi dx^\alpha\,,\qquad
e^2=e^\varphi d\rho\,,\\
e^a&=\frac{L}{g}e^\varphi\hat{e}^a\,,
\qquad a=3\,,\,4\,,
\end{split}
\end{equation}
where $\hat{e}^a$ is an orthonormal frame on the unit 
two-sphere and $\alpha=0,1$ labels the directions along 
$\mathbb{R}^{1,1}$. The topological twist is implemented by requiring that the 
contribution of the intrinsic spin connection on $S^2$ to 
the gravitino variation is cancelled by the $R$-symmetry gauge 
connection. In particular, these contributions combine as
\begin{equation}
\left(
\frac{1}{2}\omega_{(1)}\Gamma^{34}
-igA_{(1)}
\right)\epsilon
=
\frac{1}{2}\omega_{(1)}
\left(\Gamma^{34}-i\right)\epsilon\,,
\end{equation}
and hence cancel upon imposing the projection condition
\begin{equation}
\Gamma^{34}\epsilon=i\epsilon\,.
\end{equation}
By further imposing the radial projection condition
\begin{equation}
\Gamma^2\epsilon=-\epsilon\,,
\end{equation}
the Killing spinor equations reduce to the following system 
of first-order differential equations:
\begin{equation}
\begin{split}
&\partial_\rho\varphi
=\frac{2g}{3}-\frac{g}{6L^2}\,,\\
&\partial_\rho\log\left(Le^\varphi\right)
=\frac{2g}{3}+\frac{g}{3L^2}\,,
\end{split}
\end{equation}
where the first equation follows from the gaugino variation, 
and the second follows from the components of the gravitino 
variation tangent to $S^2$. The remaining components of the 
gravitino variation are satisfied provided that the Killing 
spinor obeys
\begin{equation}
\partial_\rho\epsilon
=\frac{1}{2}\partial_\rho\varphi\,\epsilon\,.
\end{equation}
Consequently, in a local frame adapted to the topological 
twist, the Killing spinor takes the form
\begin{equation}
\epsilon=e^{\varphi/2}\epsilon_0\,,
\end{equation}
where $\epsilon_0$ is a constant spinor subject to the two 
projection conditions specified above.

The resulting BPS system admits a straightforward analytical integration. In particular, subtracting the first equation from the second gives
\begin{equation}
\partial_\rho L^2=g\,,
\end{equation}
from which both $L$ and $\varphi$ can be determined explicitly. Collecting the results, the supersymmetric solution is given by
\begin{equation}
\begin{split}
&ds_5^2 = e^{2\varphi}
\left[
ds^2(\mathbb{R}^{1,1})+d\rho^2
+\frac{L^2}{g^2}ds^2(S^2)
\right]\,,\\
&A_{(1)}=\frac{1}{2g}\omega_{(1)}\,,
\qquad B_{(1)}=0\,,\\
&L^2=L_0^2+g\rho\,,\\
&\varphi=\varphi_0+\frac{2g\rho}{3}
-\frac{1}{6}
\log\left(
\frac{L_0^2+g\rho}{L_0^2}
\right)\,,
\end{split}
\end{equation}
where $L_0$ and $\varphi_0$ are integration constants. For 
$g>0$ and $L_0^2>0$, the radial coordinate is restricted to 
$\rho>-L_0^2/g$. We note that the above construction can also be adapted to 
negatively curved Riemann surfaces $\Sigma_{\mathfrak{g}}$ of 
genus $\mathfrak{g}>1$ by appropriately modifying the curvature 
and magnetic flux. With the same orientation convention, the integrated
magnetic flux is $(2\pi)^{-1}\int_{\Sigma_{\mathfrak g}}2gF_{(2)}=2-2\mathfrak g$.
In this case, however, one obtains 
$L^2=L_0^2-g\rho$, resulting in a finite upper bound on the 
radial coordinate, $\rho_\star=L_0^2/g$. As 
$\rho\rightarrow\rho_\star$, the Riemann surface collapses 
and the scalar $\varphi$ diverges, beyond which the solution 
cannot be continued within the real field configuration 
considered here. We therefore restrict our attention to the 
positively curved case, which admits an unbounded large-$\rho$ 
region.

The magnetic flux through the two-sphere is
\begin{equation}\label{eq:ns5_sphere_flux}
\frac{g}{\pi}\int_{S^2}F_{(2)}=2\,,
\end{equation}
as required by the topological twist. Upon uplifting to $D=7$, the gauge field also fibres the spindle $\Sigma_2$ over the two-sphere. To analyse the global conditions on this fibration, we introduce the $2\pi$-periodic coordinate $\vartheta=2\pi z/\Delta z$ and write
\begin{equation}\label{eq:ns5_normalised_fibration}
\Omega_{(1)}=\frac{2\pi}{\Delta z}\left(dz+\frac{1}{p}A_{(1)}\right)
=d\vartheta+\mathcal P_{(1)}\,,\qquad c=\frac{gp\Delta z}{2\pi}\,.
\end{equation}
It follows that $d\mathcal P_{(1)}=gF_{(2)}/c$, and using the period of the spindle obtained in section \ref{sec:ns5_spindle_review}, we have
\begin{equation}
c=\frac{\mathfrak p_1\mathfrak p_2+n_-n_+}{n_-n_+(n_-+n_+)}\,.
\end{equation}
In particular, the quantisation of the curvature of the circle connection over $S^2$ requires
\begin{equation}\label{eq:ns5_sphere_fibration}
t=\frac{1}{2\pi}\int_{S^2}d\Omega_{(1)}=\frac{1}{c}\in\mathbb Z\,.
\end{equation}

\subsubsection{The spindle solution}

We now turn our attention to configurations associated with NS5-branes wrapping an orbifold of the form $\Sigma_1\ltimes\Sigma_2$, where the spindle $\Sigma_2$ is non-trivially fibred over another spindle $\Sigma_1$. In contrast to the solution considered in the previous subsection, we will see that supersymmetry is realised through an anti-twist on $\Sigma_1$, rather than a conventional topological twist.

To construct such solutions, we will follow the $S^2$ case above and seek configurations preserving two-dimensional Poincaré invariance, with a radial direction parametrised by $\rho$ and a two-dimensional space $\Sigma$ which we require to be a spindle. As above, we turn on only the gauge field $A_{(1)}$, which participates in the gauging of the $R$-symmetry and simultaneously gives rise to a non-trivial fibration of $\Sigma_2$ upon uplifting to $D=7$. We thus consider the following ansatz:
\begin{equation}
\begin{split}
&ds_5^2=e^{2\varphi_1(\rho)}Y^2(x)
\left[
ds^2(\mathbb{R}^{1,1})+d\rho^2
+\frac{dx^2}{g^2U}
+\frac{U}{W}d\psi^2
\right]\,,\\
&e^\varphi=e^{\varphi_1(\rho)}Z(x)\,,\\
&A_{(1)}=\left(A_0-\frac{r}{v}\right)d\psi\,,
\qquad B_{(1)}=0\,,
\end{split}
\end{equation}
where $Y,Z,U,W$ are functions of $x$, $A_0$ and $r$ are constants, and we have introduced $v=x+r$.

A convenient choice for the orthonormal frame is
\begin{equation}
\begin{split}
e^\alpha&=e^{\varphi_1}Ydx^\alpha\,,\qquad
e^2=e^{\varphi_1}Yd\rho\,,\\
e^3&=\frac{e^{\varphi_1}Y}{g\sqrt{U}}dx\,,\qquad
e^4=e^{\varphi_1}Y\sqrt{\frac{U}{W}}d\psi\,,
\end{split}
\end{equation}
where $\alpha=0,1$ labels the directions along $\mathbb{R}^{1,1}$. Requiring that the Killing spinor is independent of the coordinates along $\mathbb{R}^{1,1}$, the corresponding components of the gravitino variation, together with the gaugino variation, imply that $Z$ is proportional to $Y$. In what follows, we choose the normalisation $Z=Y$. Moreover, it follows from the remaining algebraic Killing spinor equations that $\partial_\rho\varphi_1$ is constant. Imposing $\Gamma^{234}\epsilon=i\eta\epsilon$, with $\eta=\pm1$, and choosing the local phase $\partial_\psi\epsilon=igA_0\epsilon$, we find that, unlike in the $S^2$ case, the algebraic Killing spinor equations can be solved by imposing an $x$-dependent projection
\begin{equation}
\left(\cos\theta\,\Gamma^2+\sin\theta\,\Gamma^3\right)\epsilon=-\epsilon\,,
\end{equation}
where $\theta=\theta(x)$. From the gaugino and $\psi$-component of the gravitino variations, we obtain $\partial_x\log Z=1/(3v)$ and find that $\partial_\rho\varphi_1$ is constant. The $x$-component of the gravitino variation, together with the above projection, then gives $W\propto v^2$, while $U$ is determined by the condition $\cos^2\theta+\sin^2\theta=1$.

Setting $Z=v^{1/3}$ and $W=v^2$, the $D=5$ supersymmetric solution is given by
\begin{equation}\label{eq:ns5_spindle_spindle_solution_in_5d}
\begin{split}
&ds_5^2=e^{2\varphi_1}v^{2/3}
\left[
ds^2(\mathbb{R}^{1,1})+d\rho^2
+\frac{dx^2}{g^2U}
+\frac{U}{v^2}d\psi^2
\right]\,,\\
&e^\varphi=e^{\varphi_1}v^{1/3}\,,\\
&A_{(1)}=\left(A_0-\frac{r}{v}\right)d\psi\,,
\qquad B_{(1)}=0\,,
\end{split}
\end{equation}
where
\begin{equation}
\begin{split}
U&=4\left[v^2-\left(av-\frac{\eta r}{2}\right)^2\right]\,,\quad \varphi_1=\varphi_0+\frac{2ga}{3}\rho\,,
\end{split}
\end{equation}
$a$, $\varphi_0$ and $r$ are constants. The function $\theta(x)$ is determined by
\begin{equation}
\cos\theta=a-\frac{\eta r}{2v}\,,\qquad
\sin\theta=\frac{\sqrt{U}}{2v}\,,
\end{equation}
and the Killing spinor is
\begin{equation}
\epsilon=e^{igA_0\psi}e^{\varphi/2}e^{-\frac{\theta}{2}\Gamma^{23}}\epsilon_0\,,
\end{equation}
where $\epsilon_0$ is a constant spinor satisfying $\Gamma^2\epsilon_0=-\epsilon_0$ and $\Gamma^{234}\epsilon_0=i\eta\epsilon_0$.

We now turn our attention to determining the conditions on the coordinates $(x,\psi)$ and the parameters $a,r$ such that the two-dimensional metric parametrises a spindle. In particular, we require that the quadratic polynomial $U$ admits two distinct positive roots bounding a region in which $U>0$. This is achieved by restricting the parameters to satisfy
\begin{equation}
\lvert a\rvert>1\,,\qquad \eta ra>0\,.
\end{equation}
The two roots can then be expressed as
\begin{equation}
v_\pm=\frac{\lvert r\rvert}{2(\lvert a\rvert\mp1)}\,,
\end{equation}
with $0<v_-<v_+$, and the polynomial $U$ factorises as
\begin{equation}
U=4(a^2-1)(v-v_-)(v_+-v)\,.
\end{equation}
Consequently, the coordinate $x$ is restricted to the interval $[x_-,x_+]$, where $x_\pm=v_\pm-r$. To analyse the geometry near the endpoints of this interval, we take $v\to v_\pm+\frac{g^2U'(v_\pm)}{4}s_\pm^2$ and the leading-order metric becomes $ds^2(\Sigma)\simeq ds_\pm^2+\kappa_\pm^2s_\pm^2d\psi^2$, where
\begin{equation}
\kappa_\pm=\frac{g|U'(v_\pm)|}{2v_\pm}
=\frac{2g|r|}{v_\pm}\,.
\end{equation}
Allowing for orbifold singularities at the two poles, we require the corresponding cone angles to be $2\pi/m_\pm$, with $m_\pm$ coprime positive integers and $m_+>m_-$. This fixes the common period of $\psi$ to be
\begin{equation}
\Delta\psi=\frac{2\pi}{m_-\kappa_-}
=\frac{2\pi}{m_+\kappa_+}\,.
\end{equation}
The resulting two-dimensional orbifold $\Sigma$ is the spindle $\Sigma_1=\mathbb{WCP}^1_{[m_-,m_+]}$. Solving the above regularity conditions, we find that the parameters determining the spindle geometry are given by
\begin{equation}
\begin{split}
&a=\sgn(\eta r)\frac{m_++m_-}{m_+-m_-}\,,\\
&v_\pm=\frac{\lvert r\rvert}{4}\frac{m_+-m_-}{m_\mp}\,,\\
&\Delta\psi=\frac{\pi}{4g}\frac{m_+-m_-}{m_+m_-}\,,
\end{split}
\end{equation}
In particular, we may express the functions $U$ and $\varphi_1$ as
\begin{equation}
\begin{split}
&U=\frac{16m_+m_-}{(m_+-m_-)^2}(v-v_-)(v_+-v)\,,\\
&\varphi_1=\varphi_0+
\frac{2g}{3}\sgn(\eta r)
\frac{m_++m_-}{m_+-m_-}\rho\,.
\end{split}
\end{equation}
Moreover, the magnetic flux of the $R$-symmetry gauge field through the spindle is given by
\begin{equation}
\begin{split}
\frac{g}{\pi}\int_{\Sigma_1}F_{(2)}=\frac{gr\Delta\psi}{\pi}
\left(\frac{1}{v_-}-\frac{1}{v_+}\right)=\sgn(r)\frac{m_+-m_-}{m_+m_-}\,,
\end{split}
\end{equation}
which demonstrates that this five-dimensional spindle solution belongs to the anti-twist class. From the Killing spinor perspective, this is also reflected in the fact that $\sin\theta$ vanishes at both poles, while $\cos\theta$ takes opposite signs at $v=v_-$ and $v=v_+$. The Killing spinor therefore has opposite chiralities with respect to $\Gamma^{34}$ at the two poles of the spindle.

Using the consistent truncation ansatz constructed in section \ref{sec:truncation_to_5d}, we can uplift the above solution to $D=7$. In particular, the seven-dimensional metric takes the form
\begin{equation}\label{eq:ns5_spindle_spindle_solution_in_7d}
\begin{split}
ds_7^2={}&H^{1/5}e^{6\varphi/5}
\Bigg[
ds^2(\mathbb{R}^{1,1})+d\rho^2
+\frac{dx^2}{g^2U}+\frac{U}{v^2}d\psi^2\\
&\qquad\quad\quad\,\,
+\frac{dy^2}{4g^2P}
+\frac{P}{H}
\left(
dz+\frac{1}{p}
\left(A_0-\frac{r}{v}\right)d\psi
\right)^2
\Bigg]\,.
\end{split}
\end{equation}
As anticipated, the five-dimensional gauge field $A_{(1)}$ gives rise to a non-trivial fibration of the spindle $\Sigma_2$, parametrised by $(y,z)$, over the spindle $\Sigma_1$, parametrised by $(x,\psi)$.

As for the case of the sphere solution, we also need to impose global fibration conditions. In particular, using the connection \eqref{eq:ns5_normalised_fibration}, we have
\begin{equation}
\frac{1}{2\pi}\int_{\Sigma_1}d\Omega_{(1)}
=\frac{\sgn(r)}{2c}\frac{m_+-m_-}{m_-m_+}
=\frac{t}{m_-m_+}\,,
\end{equation}
where the last equality follows from the quantisation of the circle fibration over the coprime spindle. 
Thus $t=\sgn(r)(m_+-m_-)/(2c)$ must be an integer. 

\section{D6-branes wrapping higher-dimensional orbifolds}\label{sec:d6_branes_wrapped_on_higher_dimensional_orbifolds}

As in section \ref{sec:ns5_branes_wrapped_on_four_dimensional_orbifolds}, we will use a known spindle solution of gauged supergravity as the starting point for constructing solutions associated with branes wrapping higher-dimensional orbifolds. In the case of D6-branes, however, it is particularly natural to exploit the geometry of
their eleven-dimensional uplifts, which, in the absence of four-form flux, are purely gravitational backgrounds. The
Ricci-flat K\"ahler cones that arise in our constructions are locally associated with the families of Sasaki--Einstein metrics developed in \cite{Gauntlett:2004yd,Gauntlett:2004hh}, and their local geometrical structures are therefore not entirely new. Rather, our aim is to provide a complementary perspective on these geometries in terms of D6-branes wrapping higher-dimensional orbifolds, extending the correspondence between wrapped D6-branes and five-dimensional $Y^{p,q}$ spaces established in \cite{Ferrero:2024vmz}.

In particular, starting from the eleven-dimensional uplift of the eight-dimensional spindle solution, we make use of its
Sasaki--Einstein structure to construct a consistent truncation to six dimensions. The spindle solution of the resulting theory admits an uplift with an analogous geometrical structure, allowing us to iterate the construction and obtain a further consistent truncation to four dimensions. In this way, we recover higher-dimensional Ricci-flat K\"ahler cones from solutions of lower-dimensional gauged supergravities, and obtain a local interpretation of these geometries in terms of D6-branes wrapping successively fibred spindles. This construction addresses, at the local level, the extension to higher-dimensional orbifolds suggested in \cite{Ferrero:2024vmz}.

\subsection{Review of D6-branes wrapped on a spindle}
\subsubsection{The supersymmetric solution in eight dimensions}\label{sec:d6_spindle_solution_8d}
We first review the $D=8$ supersymmetric $\mathbb{R}^{1,4}\times \mathbb{R}^{+} \times \Sigma$ spindle solution in \cite{Ferrero:2024vmz}, whose eleven-dimensional uplift provides our seed geometry for wrapped D6-branes. This solution was constructed using a truncated sector \cite{Edelstein:2001pu} of the $D=8$ maximal $SU(2)$-gauged supergravity \cite{Salam:1984ft}. The relevant sector of the $D=8$ gauged supergravity comprises the metric, two real scalars $\varphi$, $\phi$, and a gauge field $A_{(1)}$ with $F_{(2)}=dA_{(1)}$. The Lagrangian of the eight-dimensional theory is given by
\begin{equation}\label{eq:base-8d-theory}
\begin{split}
\mathcal{L}_{(8)}
={}&(R-V_8)\vol_8
-\frac{1}{2}\,d\varphi\wedge\ast_8 d\varphi
-6\,d\phi\wedge\ast_8 d\phi -\frac{1}{2} e^{\varphi+4\phi}
  {F}_{(2)}\wedge\ast_8{F}_{(2)}\,,
\end{split}
\end{equation}
where $\ast_8$ and $\vol_8$ are defined by the eight-dimensional
Einstein-frame metric $ds_8^2$, and the scalar potential is given by
\begin{equation}
\begin{split}
V_8=-\frac{g^2}{2}e^{2\phi-\varphi}\left(4-e^{6\phi}\right)\,,
\end{split}
\end{equation}
where $g$ is the gauge coupling constant. We will use the
eleven-dimensional geometry to establish the supersymmetry of our
constructions. The supersymmetric spindle solution of \cite{Ferrero:2024vmz} is given by
\begin{equation}
\label{eq:d6_spindle_seed_in_8d}
\begin{split}
&ds_8^2
=r(yH)^{1/6}
\left[
ds^2(\mathbb{R}^{1,4})+dr^2+r^2ds^2(\Sigma)
\right]\,,\\
&ds^2(\Sigma)
=\frac{y}{g^2P}dy^2+\frac{g^2P}{4H}dz^2\,,\\
&A_{(1)}
=\left(\frac{q}{H}+\frac12\right)dz\,,\qquad
e^\varphi=r^3\sqrt{yH}\,,\qquad
e^{6\phi}=\frac{H}{y^2}\,,
\end{split}
\end{equation}
where
\begin{equation}
H=y^2+q\,,\qquad P=H-\frac{4}{g^2}y^3\,.
\end{equation}
We refer readers to \cite{Ferrero:2024vmz} for an explicit expression for the Killing spinors. We now briefly summarise the conditions on the coordinates $(y,z)$ and the spindle parameter $q$ such that the metric parametrises a spindle. It was shown in \cite{Ferrero:2024vmz} that the spindle parameter $q$ and the three real roots of $P$ $\{y_0, y_-, y_+\}$ must satisfy
\begin{equation}
\begin{split}
-\frac{g^4}{108}<q<0\,,\quad y_0<0<y_-<\frac{g^2}{6}<y_+\,.
\end{split}
\end{equation}
By taking $y\rightarrow y_i + \frac{g^2 P'(y_i)}{4y_i} s_i^2$, the leading metric near $y_{\pm}$ becomes \(ds_i^2+\kappa_i^2s_i^2dz^2\), where
\begin{equation}
\begin{split}
\kappa_-=\frac{g^3}{4y_-} - \frac{3g}{2}\,,\quad
\kappa_+=\frac{3g}{2} - \frac{g^3}{4y_+} \,.
\end{split}
\end{equation}
The two orbifold cone angles \(2\pi/n_\pm\), with $n_\pm$ coprime positive integers, require a common period
\begin{equation}
\begin{split}
\Delta z=\frac{2\pi}{n_-\kappa_-} =\frac{2\pi}{n_+\kappa_+}\,.
\end{split}
\end{equation}
Therefore the magnetic flux through the spindle is given by
\begin{equation}
\begin{split}
\frac{g}{2\pi}\int F_{(2)} = \frac{n_++n_-}{n_+n_-}\,,
\end{split}
\end{equation}
which shows that this eight-dimensional spindle solution belongs to the twist class.

\subsubsection{Uplift to eleven dimensions}\label{sec:d6_spindle_solution_11d_uplift}
In order to identify the Sasaki--Einstein structure underlying the solution \eqref{eq:d6_spindle_seed_in_8d}, we consider its uplift to $D=11$ on $S^3$. Denoting $(\theta,\alpha,\Psi)$ to be the Euler angles on $S^3$, the uplift ansatz for the $D=8$ theory \eqref{eq:base-8d-theory} is given by \cite{Ferrero:2024vmz}
\begin{equation}
\label{eq:d6_uplift}
\begin{split}
ds_{11}^2
&=e^{-\varphi/3}ds_8^2
+\frac{e^{2\varphi/3}}{g^2}
\left[
e^{-2\phi}\left(d\theta^2+\sin^2\theta\,d\alpha^2\right)
+e^{4\phi}\left(d\Psi+\mathscr C_{(1)}\right)^2
\right]\,,\\
\mathscr C_{(1)}&=-\cos\theta\,d\alpha+gA_{(1)}\,,\qquad
G_{(4)}=0\,.
\end{split}
\end{equation}
The eleven-dimensional four-form flux vanishes and the uplift is governed by the vacuum equation $R_{MN}^{(11)}=0$. We will return to the reduction to Type IIA supergravity after identifying the Calabi--Yau structure of the uplift.

For the spindle solution \eqref{eq:d6_spindle_seed_in_8d}, it is useful to note the following combinations of the two scalar fields $\varphi,\phi$:
\begin{equation}
e^{-\varphi/3}=\frac{1}{r(yH)^{1/6}}\,,\qquad
e^{2\varphi/3-2\phi}=r^2y\,,\qquad
e^{2\varphi/3+4\phi}=r^2\frac{H}{y}\,.
\end{equation}
Substituting these into \eqref{eq:d6_uplift}, we find that the overall warp factor cancels and the eleven-dimensional metric takes the form
\begin{equation}
\label{eq:d6_cy3_spindle_ypq_cone_in_11d}
ds_{11}^2=ds^2(\mathbb{R}^{1,4})+dr^2+r^2ds^2(Y_5)\,,
\end{equation}
with
\begin{equation}
\label{eq:d6_link_in_spindle_coordinates}
\begin{split}
ds^2(Y_5)
={}&\frac{y}{g^2P}dy^2+\frac{g^2P}{4H}dz^2
+\frac{y}{g^2}d\theta^2+\frac{y}{g^2}\sin^2\theta \,d\alpha^2\\
&+\frac{H}{g^2y}
\left[
d\Psi-\cos\theta\,d\alpha
+g\left(\frac{q}{H}+\frac{1}{2}\right)dz
\right]^2\,.
\end{split}
\end{equation}
This expression uses the gauge of \eqref{eq:d6_spindle_seed_in_8d} and it is the
local $Y^{p,q}$ metric with the normalisation $\operatorname{Ric}(g_{Y_5})=4g_{Y_5}$.

The Reeb direction of $Y_5$ will be relevant to the consistent truncation to six dimensions. To identify this direction, we introduce the local coordinates and one-form
\begin{equation}
\xi=\frac{g}{2}z\,,\qquad
\tau=\Psi+\frac{3g}{2}z\,,\qquad
\beta=d\tau-\cos\theta\,d\alpha\,.
\end{equation}
Since $H=y^2+q$, we have
$d\Psi+\mathscr C_{(1)}=\beta-2y^2d\xi/H$, and the two terms in
\eqref{eq:d6_link_in_spindle_coordinates} involving $dz$ and
$d\Psi$ can now be rearranged as
\begin{equation}
\frac{P}{H}d\xi^2
+\frac{H}{g^2y}\left(\beta-\frac{2y^2}{H}d\xi\right)^2
=
\left(d\xi-\frac{2y}{g^2}\beta\right)^2
+\frac{P}{g^2y}\beta^2\,.
\end{equation}
We therefore obtain the canonical form for \eqref{eq:d6_link_in_spindle_coordinates},
\begin{equation}\label{eq:canonical_form_y5}
\begin{split}
&ds^2(Y_5)=\eta^2+ds_T^2\,,\\
&\eta=d\xi-\frac{2y}{g^2}\beta\,,
\end{split}
\end{equation}
with the transverse metric given by
\begin{equation}\label{eq:transverse_4d_kahler_einstein}
\begin{split}
&ds_T^2=\frac{y}{g^2P}dy^2
+\frac{P}{g^2y}\beta^2
+\frac{y}{g^2}\left(d\theta^2+\sin^2\theta \,d\alpha^2\right)\,,
\end{split}
\end{equation}
which is K\"ahler--Einstein with $\operatorname{Ric}(g_T)=6g_T$. 

We now choose the orientation for which $d\eta=2J_T$, where the K\"ahler form $J_T$ is given by
\begin{equation}
J_T=-\frac{1}{g^2}
\left(dy\wedge\beta+y\sin\theta\,d\theta\wedge d\alpha\right).
\end{equation}
The cone in \eqref{eq:d6_cy3_spindle_ypq_cone_in_11d} is thus locally a Calabi--Yau three-fold, with K\"ahler form $d(r^2\eta) / 2$. Finally, $\eta(\partial_\xi)=1$ and $\iota_{\partial_\xi}d\eta=0$ at fixed $\tau$. Hence the unit Reeb vector is
\begin{equation}
\label{eq:d6_reeb}
\mathcal{R}=\partial_\xi \rvert_\tau
=\frac{2}{g}\partial_z-3\partial_\Psi\,.
\end{equation}
In particular, we see that the Reeb direction involves both the circle of the original spindle and $\partial_\Psi$. Gauging the Reeb isometry by a one-form $\mathcal{A}_{(1)}$, as we will do in the truncation to six dimensions, gives the one-form
\begin{equation}
\eta+\frac{g}{2}\mathcal{A}_{(1)}
=\frac{g}{2}\left(dz+\mathcal{A}_{(1)}\right)
-\frac{2y}{g^2}\beta\,.
\end{equation}
The desired $z$-fibration therefore follows from gauging the Reeb
direction while keeping the transverse coordinate $\tau$ fixed (\textit{i.e.} $dz \rightarrow dz+\mathcal{A}_{(1)}$ and $d\Psi \rightarrow d\Psi-3g\mathcal{A}_{(1)}/2$).

An advantage of working in $D=11$ is that the supersymmetry of the solutions can be understood in terms of the geometry of their uplifts. In particular, since $G_{(4)}=0$, the Killing spinor equation in eleven dimensions reduces to $\nabla_M\epsilon=0$. For a metric of the form \eqref{eq:ricci_flat_kahler_cone_structure_in_11d}, the existence of a Sasaki--Einstein structure on the link implies that the cone has restricted holonomy contained in $SU(m)$, where $m$ is the complex dimension of the cone. Consequently, the parallel spinors on the cone, together with the constant spinors on the Minkowski factor, give rise to supersymmetry in eleven dimensions. We will make use of this observation in the construction of the solutions below.

In order to interpret these solutions in terms of D6-branes, we must also consider their reduction to Type IIA supergravity. From the form of the uplift ansatz \eqref{eq:d6_uplift}, a natural choice would be to reduce along the circle parametrised by $\Psi$. However, in order for supersymmetry to be preserved upon reduction, the eleven-dimensional Killing spinors must have vanishing Kosmann derivative along the reduction circle.\footnote{The importance of distinguishing between different choices of the M-theory reduction circle for wrapped D6-brane backgrounds was previously emphasised in \cite{Brugues:2002ff}.} For the parallel spinors associated with the Calabi--Yau structure, we may equivalently require that the isometry preserves both the K\"ahler form and the holomorphic volume form of the cone.

With the choice of K\"ahler form made above, the holomorphic three-form can then be written as
\begin{equation}
\begin{split}
\Upsilon={}&\frac{r^2e^{-i\Psi}}{g^2\sqrt{P}}(dr+ir\eta)\wedge
\left(y\,dy-iP\beta\right)\wedge
\left(d\theta-i\sin\theta\,d\alpha\right).
\end{split}
\end{equation}
We note that the closure of $\Upsilon$ follows from $P'/(2y)=1-6y/g^2$ and $\tau=\Psi+3\xi$. With the derivatives taken in the original coordinates of \eqref{eq:d6_link_in_spindle_coordinates}, we have
\begin{equation}\label{eq:d6_circle_charges}
\mathcal L_{\partial_\Psi}\Upsilon=-i\Upsilon\,,\qquad
\mathcal L_{\partial_\alpha}\Upsilon=\mathcal L_{\partial_z}\Upsilon=0\,,
\end{equation}
where $\mathcal L$ is the Lie derivative. In particular, although the metric and K\"ahler form are invariant under $\partial_\Psi$, the corresponding parallel spinors are charged under this isometry. We will instead reduce along the circle generated by $\partial_\alpha$, which is a generator of the $SU(2)$ acting on the transverse three-sphere. As we shall see, the subsequent fibrations constructed in this section preserve this $SU(2)$ action. Since $SU(2)$ is semisimple, its action on the one-dimensional space of parallel holomorphic volume forms on each cone is trivial, so the same choice of reduction circle can be made for all these solutions. The invariance of the cone spinors under this $SU(2)$ also allows us to interpret the solutions within the $D=8$ gauged supergravity.

To obtain the corresponding Type IIA uplift ansatz, we write the coefficients of the metric on the transverse three-sphere in \eqref{eq:d6_uplift} as
\begin{equation}
a=\frac{e^{2\varphi/3-2\phi}}{g^2}\,,\qquad
b=\frac{e^{2\varphi/3+4\phi}}{g^2}\,,\qquad
\mathcal D=a\sin^2\theta+b\cos^2\theta\,.
\end{equation}
Introducing the $2\pi$-periodic coordinate $\widetilde\alpha=\alpha/2$, the eleven-dimensional metric can be decomposed in the standard form
\begin{equation}
ds_{11}^2=e^{-2\Phi/3}ds_{10,\mathrm{str}}^2
+e^{4\Phi/3}(d\widetilde\alpha+C_{(1)})^2\,,
\end{equation}
where $ds_{10,\mathrm{str}}^2$, $\Phi$ and $C_{(1)}$ denote the ten-dimensional string-frame metric, dilaton and RR one-form potential, respectively. Completing the square in \eqref{eq:d6_uplift}, we then obtain
\begin{equation}\label{eq:d6_susy_iia_uplift}
\begin{split}
ds_{10,\mathrm{str}}^2
&=(4\mathcal D)^{1/2}\left[
e^{-\varphi/3}ds_8^2+a\,d\theta^2+
\frac{ab\sin^2\theta}{\mathcal D}\left(d\Psi+gA_{(1)}\right)^2\right]\,,\\
e^{4\Phi/3}&=4\mathcal D\,,\qquad
C_{(1)}=-\frac{b\cos\theta}{2\mathcal D}\left(d\Psi+gA_{(1)}\right)\,,\qquad
B_{(2)}=C_{(3)}=0\,,
\end{split}
\end{equation}
where the NS two-form $B_{(2)}$ and the RR three-form $C_{(3)}$ vanish as in the purely metric uplift ansatz. The transverse two-sphere in ten dimensions is now parametrised by $(\theta,\Psi)$, where $\Psi$ has period $2\pi$ following the reduction. In particular, with $F^{\rm RR}_{(2)}=dC_{(1)}$, we find that the transverse magnetic flux is
\begin{equation}
\frac{1}{2\pi}\int_{S^2}F^{\rm RR}_{(2)}=1\,,
\end{equation}
in the above circle normalisation. Thus the supersymmetry-preserving choice of circle yields a Type IIA configuration with D6-brane magnetic charge, while the solution in eight dimensions and its uplift to eleven dimensions are unchanged.



\subsection{Consistent truncation to six dimensions}\label{sec:truncation_to_6d}
Having identified the Sasaki--Einstein structure of $Y_5$, we now construct a consistent truncation on $Y_5$ to six dimensions. We retain two scalar fields $v$ and $u$, parametrising the breathing and squashing modes of $Y_5$, respectively, and the gauge field $\mathcal{A}_{(1)}$ which gauges the Reeb isometry as discussed above. We take the following purely geometrical ansatz:
\begin{equation}
\label{eq:d11_to_d6_truncation}
\begin{split}
ds_{11}^2
&=e^{-5v/2}ds_6^2
  +\frac{e^{2v}}{g^2}\left(e^{-2u}ds_T^2
  +e^{8u}\Theta^2\right)\,,
\qquad G_{(4)}=0\,,\\
\Theta
&=\eta+\frac{g}{2}\mathcal{A}_{(1)}
=\frac{g}{2}\left(dz+\mathcal{A}_{(1)}\right)
 -\frac{2y}{g^2}\beta\,,
\end{split}
\end{equation}
where $ds_6^2$ is the six-dimensional Einstein-frame metric. The original spindle uplift \eqref{eq:d6_cy3_spindle_ypq_cone_in_11d} is recovered by taking
\begin{equation}
\label{eq:reset_to_original_spindle_solution}
v=\log \left(gr\right)\,,\quad u=0\,,\quad \mathcal{A}_{(1)}=0\,,\quad
ds_6^2=\left(gr\right)^{5/2}\left[ds^2(\mathbb{R}^{1,4})+dr^2\right]\,.
\end{equation}
For completeness, the $D=8$ form of this ansatz is
\begin{equation}\label{eq:8d_truncation_ansatz}
\begin{split}
&ds_8^2
=e^{\varphi/3}\left[
e^{-5v/2}ds_6^2
+\frac{e^{2v-2u}}{g^2}
\left(
\frac{y}{g^2P}\,dy^2
+\frac{g^2P}{4y^2}\,e^{10u-6\phi}\left(dz+\mathcal{A}_{(1)}\right)^2
\right)\right]\,,\\
&A_{(1)}
=\frac32\,dz-e^{10u-6\phi}\left(dz+\mathcal{A}_{(1)}\right) \,,\\
&e^{6\phi}=\frac{P}{y^2}+\frac{4y}{g^2}e^{10u}\,,
\quad
e^\varphi=\frac{e^{3v-3u}}{g^3}\,y^{3/2}e^{3\phi}\,.
\end{split}
\end{equation}
The $D=11$ truncation ansatz \eqref{eq:d11_to_d6_truncation} is motivated by the consistent truncation on seven-dimensional Sasaki--Einstein spaces considered in \cite{Gauntlett:2009zw}. Here, however, we truncate on a five-dimensional Sasaki--Einstein space and restrict to the purely metric sector of the eleven-dimensional theory.\footnote{We return to the results of \cite{Gauntlett:2009zw} in section \ref{sec:truncation_to_4d}. In addition, following the approach of \cite{Gauntlett:2009zw}, one can further extend the six-dimensional truncation in \eqref{eq:d11_to_d6_truncation} by adding four-form flux terms constructed from the Sasaki--Einstein structure.}

Substituting the ansatz \eqref{eq:d11_to_d6_truncation} into the $D=11$ equations of motion, we obtain the $D=6$ equations
\begin{equation}
\begin{split}
&d{\ast_6 du}  =  \frac{1}{40}e^{9v/2+8u}
  \mathcal{F}_{(2)}\wedge\ast_6\mathcal{F}_{(2)}- \frac{6}{5}g^2e^{-9v/2}\left(e^{2u}-e^{12u}\right)\vol_6\,,\\
&d{\ast_6 dv}  = \frac{1}{40}e^{9v/2+8u}
  \mathcal{F}_{(2)}\wedge\ast_6\mathcal{F}_{(2)} + \frac{1}{5}g^2e^{-9v/2}\left(24e^{2u}-4e^{12u}\right)\vol_6\,, \\
&d\left(e^{9v/2+8u} {\ast_6\mathcal{F}_{(2)}} \right) = 0\,,
\end{split}
\end{equation}
and
\begin{equation}
\begin{split}
&R_{\mu\nu}={}
\frac{45}{4}\,\partial_\mu v\,\partial_\nu v
+20\,\partial_\mu u\,\partial_\nu u
+\frac14 V_6\,g_{\mu\nu}+\frac18 e^{9v/2+8u}
\left(\mathcal F_{\mu\rho}\mathcal F_\nu{}^\rho
-\frac18g_{\mu\nu}\mathcal F^2\right)\,.
\end{split}
\end{equation}
where $\mathcal{F}_{(2)}=d\mathcal{A}_{(1)}$, $\mathcal F^2=\mathcal F_{\mu\nu}\mathcal F^{\mu\nu}$ and the scalar potential $V_6$ is
\begin{equation}
V_6=-4g^2e^{-9v/2}\left(6e^{2u}-e^{12u}\right)\,.
\end{equation}
The corresponding $D=6$ Lagrangian is given by
\begin{equation}
\label{eq:d6_reduced_action}
\begin{split}
\mathcal{L}_{(6)}
={}&(R-V_6)\vol_6
-\frac{45}{4}\,dv\wedge\ast_6 dv
-20\,du\wedge\ast_6 du-\frac{1}{8} e^{9v/2+8u}
  \mathcal{F}_{(2)}\wedge\ast_6\mathcal{F}_{(2)}\,,
\end{split}
\end{equation}
where $\ast_6$ and $\vol_6$ are defined by the six-dimensional
Einstein-frame metric $ds_6^2$.

We note that for a general configuration with non-zero gauge field strength, consistency of the truncation requires us to keep both scalar fields. The geometrical interpretation of $u$ as the squashing mode, which scales the Reeb fibre relative to the transverse K\"ahler--Einstein space, is manifest in the eleven-dimensional ansatz. By contrast, the two modes enter the $D=8$ ansatz \eqref{eq:8d_truncation_ansatz} non-linearly, which explains why a direct construction in eight dimensions is more involved than the spindle truncations in \cite{Cheung:2022ilc, Couzens:2022lvg, Faedo:2022rqx}.

\subsection{Solutions in $D= 6$}\label{sec:6d_solutions}

Within the six-dimensional theory \eqref{eq:d6_reduced_action}, we will construct solutions in which the magnetic gauge field $\mathcal{A}_{(1)}$ gives rise to a non-trivial fibration of the original spindle upon uplifting to $D=8$. As in section \ref{sec:ns5_branes_wrapped_on_four_dimensional_orbifolds}, we will consider solutions on a two-sphere and on a spindle. In the present case we can also construct a solution on the product of two two-spheres. As discussed in section \ref{sec:d6_spindle_solution_11d_uplift}, we establish supersymmetry by considering the geometry of their eleven-dimensional uplifts.


\subsubsection{The twisted $S^2$ solution}\label{sec:6d_twist_s2_solution}
We begin with the topologically twisted $S^2$ solution. To implement the twist, we identify the appropriately normalised gauge connection associated with the Reeb isometry with the spin connection on the two-sphere, so that their contributions to the Killing spinor equation cancel. Geometrically, the topological twist is related to the cancellation between the first Chern classes of the tangent and normal bundles of the wrapped cycle. In our construction, this is realised explicitly through the Ricci-flat K\"ahler geometry of the eleven-dimensional uplift. The $D=6$ twisted $S^2$ solution admitting a supersymmetric uplift is given by
\begin{equation}
\label{eq:d_6_single_twist_s2_solution}
\begin{split}
&ds_6^2=e^{5v/2}\left[ds^2(\mathbb{R}^{1,2})+d\rho^2+\frac{\rho^2}{8}ds^2(S^2)\right]\,,\\
&\mathcal{A}_{(1)} =\frac{2}{3g} \omega_{(1)}\,, \\
&u = \frac{1}{10}\log\left(\frac{3}{4}\right)\,,\quad v =\log\!\left[g\left(\frac34\right)^{3/5}\rho \right]\,.
\end{split}
\end{equation}
where $\omega_{(1)}$ is the spin connection one-form on $S^2$ with $d \omega_{(1)} = \vol(S^2)$. Using \eqref{eq:d11_to_d6_truncation}, the $D=11$ uplifted solution is 
\begin{equation}
\label{eq:d_11_single_twist_s2_solution}
\begin{split}
ds_{11}^2
&=ds^2(\mathbb{R}^{1,2})+d\rho^2+\rho^2\left[
  \frac{3}{4}ds_T^2 + \frac{1}{8}ds^2(S^2)
  +\frac{9}{16}\Theta^2\right]\,,
\end{split}
\end{equation}
where $\Theta=\eta+\frac{1}{3}\omega_{(1)}$. Together with $G_{(4)}=0$, the uplift is locally supersymmetric because its eight-dimensional cone is Ricci-flat K\"ahler. This can be seen by noting that as $d\eta=2J_T$ and $\operatorname{Ric}(g_T)=6g_T$, the metric on the seven-dimensional link is $g_7=g_B+\eta_7^2$, where
\begin{equation}
\begin{split}
&g_B=\frac34g_T+\frac18g_{S^2}\,,\\
&\eta_7=\frac34\Theta=\frac34\eta+\frac14\omega_{(1)}\,.
\end{split}
\end{equation}
Hence,
\begin{equation}
\begin{split}
\operatorname{Ric}(g_B)=8g_B\,,\quad
d\eta_7=\frac32J_T+\frac14\vol(S^2)=2J_B\,,
\end{split}
\end{equation}
with $J_B=\frac34J_T+\frac18\vol(S^2)$. The second identity makes the cone K\"ahler, and the K\"ahler form of the cone is
\begin{equation}
\begin{split}
J_{\rm cone}=\rho\,d\rho\wedge\eta_7+\rho^2J_B
=\frac12d\left(\rho^2\eta_7\right)\,.
\end{split}
\end{equation}
This is integrable, and we have $\operatorname{Ric}(g_7)=6g_7$, which is exactly the Einstein constant for an eight-dimensional Ricci-flat cone. At the level of the local eleven-dimensional geometry, the Calabi--Yau four-fold obtained here is a particular realisation of the construction in \cite{Gomis:2001vg},
and may equivalently be understood within the Sasaki--Einstein construction of \cite{Gauntlett:2004hh}.
Our construction provides a complementary interpretation of this geometry in terms of D6-branes wrapping
$S^2\ltimes\Sigma_2$.

The magnetic flux through the two-sphere is
\begin{equation}\label{eq:d6_sphere_flux}
\frac{3g}{4\pi}\int_{S^2}\mathcal F_{(2)}=2\,,
\end{equation}
as expected for the topological twist. In $D=8$, the gauge field fibres the original spindle over $S^2$ via $dz+\mathcal A_{(1)}$. For the canonically normalised connection
$\Omega_{(1)}=(2\pi/\Delta z)(dz+\mathcal A_{(1)})$, a globally defined metric fibration would require
\begin{equation}\label{eq:d6_sphere_fibration}
\frac{1}{2\pi}\int_{S^2}d\Omega_{(1)}=\frac{8\pi}{3g\Delta z}\in\mathbb Z\,.
\end{equation}
For the distinct coprime spindle weights considered here, this integrality condition cannot be satisfied. Although this integrality condition cannot be satisfied for distinct coprime spindle weights, the obstruction can in theory be circumvented by taking a suitable finite quotient of the original spindle along its azimuthal direction. Such a quotient modifies the global angular identifications without altering the local solution.

\subsubsection{The twisted $S_1^2\times S_2^2$ solution}\label{sec:6d_twist_s2_s2_solution}
A simple extension of the previous solution \eqref{eq:d_6_single_twist_s2_solution} is to introduce a second two-sphere and include it in the topological twist. The resulting $D=6$ twisted $S_1^2\times S_2^2$ solution admitting a supersymmetric uplift is given by
\begin{equation}
\begin{split}
&ds_6^2=e^{5v/2}\left[-dt^2+d\rho^2+\frac{\rho^2}{10}\left(ds^2(S_1^2)+ds^2(S_2^2)\right)\right]\,,\\
&\mathcal{A}_{(1)} =\frac{2}{3g}\left( \omega_{1,(1)}+\omega_{2,(1)}\right)\,, \\
&u = \frac{1}{10}\log\left(\frac{3}{5}\right)\,,\quad v =\log\!\left[g\left(\frac35\right)^{3/5}\rho \right]\,.
\end{split}
\end{equation}
where $\omega_{1,(1)}$ and $\omega_{2,(1)}$  are the spin connection one-forms on $S_1^2$ and $S_2^2$ respectively with $d \omega_{1,(1)} = \vol(S_1^2)$ and $d \omega_{2,(1)} = \vol(S_2^2)$. Using \eqref{eq:d11_to_d6_truncation}, the $D=11$ uplifted solution is 
\begin{equation}
\begin{split}
ds_{11}^2&=-dt^2+d\rho^2+\rho^2\left[
\frac35ds_T^2
+\frac1{10}ds^2(S_1^2)+\frac1{10}ds^2(S_2^2)
+\frac9{25}\Theta^2
\right]\,,\\
\Theta&=\eta+\frac13\left(\omega_{1,(1)}+\omega_{2,(1)}\right)\,.
\end{split}
\end{equation}
This is again supersymmetric, as the ten-dimensional cone is Ricci-flat K\"ahler and $G_{(4)}=0$. Following the analysis of the single $S^2$ case, the metric on the nine-dimensional link is $g_B+\eta_9^2$, where
\begin{equation}
\begin{split}
&g_B=\frac35g_T+\frac{1}{10}g_{S_1^2}+\frac{1}{10}g_{S_2^2}\,,\\
&\eta_9=\frac35\Theta=\frac35\eta+\frac15\omega_{1,(1)}+\frac15\omega_{2,(1)}\,.
\end{split}
\end{equation}
Hence,
\begin{equation}
\begin{split}
\operatorname{Ric}(g_B)=10g_B\,,\quad
d\eta_9=\frac65J_T+\frac15\vol(S_1^2)+\frac15\vol(S_2^2)=2J_B\,,
\end{split}
\end{equation}
with $J_B=\frac35J_T+\frac{1}{10}\vol(S_1^2)+\frac{1}{10}\vol(S_2^2)$. The K\"ahler form of the cone is
\begin{equation}
\begin{split}
J_{\rm cone}=\rho\,d\rho\wedge\eta_9+\rho^2J_B
=\frac12d\left(\rho^2\eta_9\right)\,.
\end{split}
\end{equation}
The resulting nine-dimensional link is therefore locally Sasaki--Einstein, and the associated ten-dimensional cone is locally Ricci-flat K\"ahler. The nine-dimensional Sasaki--Einstein geometry may be understood as a product-base specialisation of the higher-dimensional construction in \cite{Gauntlett:2004hh}.

The topological twist is imposed on each two-sphere separately, with magnetic fluxes
\begin{equation}
\frac{3g}{4\pi}\int_{S_i^2}\mathcal F_{(2)}=2\,,\qquad i=1\,,\,2\,.
\end{equation}
Consequently, the fibration number for each two-sphere must independently satisfy \eqref{eq:d6_sphere_fibration}. The same obstruction encountered for the single two-sphere solution therefore applies here.

\subsubsection{The spindle solution}\label{sec:spindle_spindle_solution_in_6d}
We now consider a solution in which the two-sphere of section \ref{sec:6d_twist_s2_solution} is replaced by a spindle. The $D=6$ solution admitting a supersymmetric eleven-dimensional uplift is given by
\begin{equation}
\begin{split}
&ds_6^2=e^{5v/2}\left[ds^2(\mathbb{R}^{1,2})+d\rho^2+\rho^2\left(\frac{x^2}{K}dx^2+\frac{K}{M}d\psi^2\right)\right]\,,\\
&\mathcal{A}_{(1)} =\frac{2}{g}\left(\frac{r}{M}-a_0\right)d\psi\,,\\
&e^u = \left(\frac{M}{x^3}\right)^{1/10}\,,\quad e^v=2g \rho \sqrt{x}\left(\frac{M}{x^3}\right)^{1/10}\,,
\end{split}
\end{equation}
where we have
\begin{equation}
\begin{split}
&M=x^3+r\,,\quad
K=M-4x^4\,.
\end{split}
\end{equation}
The $D=11$ uplifted solution is
\begin{equation}
\begin{split}
ds_{11}^2={}&ds^2(\mathbb R^{1,2})+d\rho^2\\
&+\rho^2\left[
\frac{x^2}{K}\,dx^2+\frac{K}{M}\,d\psi^2
+4x\,ds_T^2
+\frac{4M}{x^2}\left(\eta+\left(\frac{r}{M}-a_0\right)d\psi\right)^2
\right]\,.
\end{split}
\end{equation}
With the gauge choice $a_0=1$, we can rewrite the metric as
\begin{equation}
\label{eq::d6_spindle_spindle_solution_in_11d}
\begin{split}
ds_{11}^2={}&ds^2(\mathbb R^{1,2})+d\rho^2+\rho^2\Bigg[
\frac{x^2}{K}\,dx^2+4x\,ds_T^2+ \frac{4K}{x^2}\eta^2 +\left(4x\eta - d\psi\right)^2 \Bigg]\,.
\end{split}
\end{equation}
The K\"ahler form of the cone is
\begin{equation}
\begin{split}
J_{\rm cone}=\rho\,d\rho\wedge\left(4x\eta - d\psi\right)+\rho^2 \left(2dx\wedge \eta + 4x J_T\right)
=\frac12d\left(\rho^2 \left[4x\eta - d\psi\right]\right)\,,
\end{split}
\end{equation}
with
\begin{equation}\label{eq:spindle_spindle_11d_kahler_einstein_info}
\begin{split}
&g_B =\frac{x^2}{K}\,dx^2+4x\,ds_T^2+ \frac{4K}{x^2}\eta^2 \,,\\
&J_B = 2dx\wedge \eta + 4x J_T\,,\\
&\eta_7 =4x\eta - d\psi \,,
\end{split}
\end{equation}
and we have $\operatorname{Ric}(g_B)=8g_B$. The associated eight-dimensional cone is therefore locally Ricci-flat K\"ahler and admits local parallel spinors. The seven-dimensional Sasaki--Einstein metric obtained
above is locally a particular realisation of the
higher-dimensional Sasaki--Einstein construction of
\cite{Gauntlett:2004hh}, with the transverse
K\"ahler--Einstein metric of the original
$Y^{p,q}$ geometry serving as the four-dimensional
K\"ahler--Einstein base. From this perspective, the
construction amounts to a successive application of
the same geometric structure that underlies the
original spindle solution. We will make use of the Sasaki--Einstein structure in \eqref{eq:spindle_spindle_11d_kahler_einstein_info} in the truncation to four dimensions below.

We now consider the conditions on the coordinates $(x,\psi)$ and the parameter $r$ such that the metric parametrises a spindle. On $x>0$, the polynomial function $K$ attains a maximum at $x=3/16$. It has two distinct positive roots bounding a region with $K>0$ when
\begin{equation}
\begin{split}
-\frac{27}{16384}<r<0\,,\quad
0<x_{-}<\frac{3}{16}<x_+\,,
\end{split}
\end{equation}
where the polynomial function $M$ is also positive on the interval $[x_-,x_+]$. Now we study the behaviour of the metric near $x_\pm$ to leading order. By taking $x\rightarrow x_\pm + \frac{K'(x_\pm)}{4x_\pm^2} s_\pm^2$, the leading metric becomes \(ds_\pm^2+\kappa_\pm^2s_\pm^2d\psi^2\), where
\begin{equation}
\begin{split}
\kappa_-=\frac{3}{4x_-}-4\,,\quad
\kappa_+=4-\frac{3}{4x_+}\,.
\end{split}
\end{equation}
The two orbifold cone angles \(2\pi/m_\pm\), with $m_\pm$ coprime positive integers, require a common period
\begin{equation}
\begin{split}
\Delta\psi=\frac{2\pi}{m_-\kappa_-} =\frac{2\pi}{m_+\kappa_+}\,.
\end{split}
\end{equation}
Therefore the magnetic flux through the spindle is given by
\begin{equation}
\begin{split}
\frac{3g}{4\pi}\int \mathcal{F}_{(2)} = \frac{m_++m_-}{m_+m_-}\,,
\end{split}
\end{equation}
which shows that this six-dimensional spindle solution belongs to the twist class.

We now impose the fibration conditions as for the sphere. Using the connection $\Omega_{(1)}=(2\pi/\Delta z)(dz+\mathcal A_{(1)})$, we have
\begin{equation}
\frac{1}{2\pi}\int_{\Sigma_1}d\Omega_{(1)}
=\frac{4\pi}{3g\Delta z}\frac{m_-+m_+}{m_-m_+}
=\frac{t}{m_-m_+}\,,
\end{equation}
and hence $t=4\pi(m_-+m_+)/(3g\Delta z)\in\mathbb Z$. For completeness, we also provide below the uplifted version of this solution in $D=8$
\begin{equation}\label{eq:8d_spindle_spindle_solution}
\begin{split}
ds_8^2={}&2\rho\sqrt{xy}e^{\phi}\Bigg[
ds^2(\mathbb R^{1,2})+d\rho^2
+\rho^2\Bigg(
\frac{x^2}{K}\,dx^2+\frac{K}{M}\,d\psi^2
+\frac{4xy}{g^2P}\,dy^2\\
&\qquad\qquad\qquad\qquad\qquad\qquad\quad
+\frac{g^2PM}{x^2y^2}\,e^{-6\phi}
\Bigg(dz+ \frac{2}{g}\Bigg(\frac{r}{M}-a_0\Bigg)d\psi\ 
\Bigg)^2
\Bigg)\Bigg]\,,\\
A_{(1)}={}&\frac32\,dz
-\frac{M}{x^3}\,e^{-6\phi}
\left(dz+\frac{2}{g}\left(\frac{r}{M}-a_0\right)d\psi\right)\,,\\
e^{6\phi}={}&\frac{H}{y^2}+\frac{4ry}{g^2x^3}\,, \quad e^\varphi=8\rho^3(xy)^{3/2}e^{3\phi}\,.
\end{split}
\end{equation}
which is a local $\mathbb{R}^{1,2}\times \mathbb{R}^{+} \times \Sigma_1\ltimes \Sigma_2$ solution whose supersymmetric Type IIA uplift follows from \eqref{eq:d6_susy_iia_uplift}. In analogy with the constructions of \cite{Faedo:2024upq}, the existence of the double-spindle solution suggests the possibility of constructing more general quadrilateral solutions describing D6-branes wrapped on four-dimensional orbifolds.

\subsection{Consistent truncation to four dimensions}\label{sec:truncation_to_4d}
The eleven-dimensional uplift \eqref{eq::d6_spindle_spindle_solution_in_11d} of the six-dimensional spindle solution has the same geometrical structure as the uplift of the original eight-dimensional spindle solution \eqref{eq:d6_cy3_spindle_ypq_cone_in_11d}, but with the cone now taken over a seven-dimensional Sasaki--Einstein space. We can therefore follow the construction of section \ref{sec:truncation_to_6d} to obtain a consistent truncation to four dimensions. Using the transverse K\"ahler--Einstein metric and Reeb one-form given in \eqref{eq:spindle_spindle_11d_kahler_einstein_info}, we take the ansatz
\begin{equation}
\begin{split}
ds_{11}^2&= e^{-7\chi}ds_4^2\\
&\quad+\frac{e^{2\chi}}{g^2}\left[e^{-2\sigma}\left(
\frac{x^2}{K}\,dx^2+4x\,ds_T^2+\frac{4K}{x^2}\eta^2\right) +e^{12\sigma}\left[4x\eta - d\psi+g\mathcal{B}_{(1)}\right]^2 \right]\,,\\
G_{(4)} & =0 \,.
\end{split}
\end{equation}
Here $ds_4^2$ is the four-dimensional Einstein-frame metric, and $\chi$ and $\sigma$ parametrise the breathing and squashing modes of the seven-dimensional Sasaki--Einstein space, respectively. The gauge field $\mathcal{B}_{(1)}$ now gauges the Reeb isometry of this space. This ansatz is a special case of the universal Sasaki--Einstein reduction of \cite{Gauntlett:2009zw}. We set the Freund--Rubin integration constant in their equation (B.12) and the remaining four-form modes to zero, so that the eleven-dimensional four-form equation is satisfied.

If we either substitute the above ansatz into the $D=11$ equations of motion or directly use the results from \cite{Gauntlett:2009zw}, we obtain
\begin{equation}
\begin{split}
&d{\ast_4} d\chi
=-\frac17 V_4\vol_4
+\frac1{14}e^{9\chi+12\sigma}
\,\mathcal G_{(2)}\wedge\ast_4\mathcal G_{(2)}\,,\\
&d{\ast_4} d\sigma
=\frac{8g^2}{7} e^{-9\chi}
\left(e^{16\sigma}-e^{2\sigma}\right)\vol_4
+\frac1{14}e^{9\chi+12\sigma}
\,\mathcal G_{(2)}\wedge\ast_4\mathcal G_{(2)}\,,\\
&d\left(e^{9\chi+12\sigma} {\ast_4\mathcal{G}_{(2)}}\right) = 0\,,
\end{split}
\end{equation}
and
\begin{equation}
\begin{split}
R_{\mu\nu}
=\frac{63}{2}\,\partial_\mu\chi\,\partial_\nu\chi
+42\,\partial_\mu\sigma\,\partial_\nu\sigma
+\frac12 V_4 g_{\mu\nu}
+\frac12 e^{9\chi+12\sigma} \left(
\mathcal G_{\mu\rho}\mathcal G_\nu{}^\rho
-\frac14 g_{\mu\nu}\mathcal G^2
\right)\,,
\end{split}
\end{equation}
where $\mathcal{G}_{(2)}=d\mathcal{B}_{(1)}$, $\mathcal G^2=\mathcal G_{\mu\nu}\mathcal G^{\mu\nu}$ and the scalar potential $V_4$ is
\begin{equation}
V_4=-6g^2e^{-9\chi}\left(8e^{2\sigma} - e^{16\sigma}\right)\,.
\end{equation}
The resulting four-dimensional Lagrangian is given by
\begin{equation}
\label{eq:d4_reduced_action}
\begin{split}
\mathcal{L}_{(4)}
={}&(R-V_4)\vol_4
-\frac{63}{2}d\chi\wedge\ast_4 d\chi
-42d\sigma\wedge\ast_4 d\sigma-\frac{1}{2} e^{9\chi+12\sigma}
  \mathcal{G}_{(2)}\wedge\ast_4\mathcal{G}_{(2)}\,,
\end{split}
\end{equation}
where $\ast_4$ and $\vol_4$ are defined by the four-dimensional Einstein-frame metric $ds_4^2$. For completeness, we can also express this truncation in terms of the fields of the six-dimensional theory:
\begin{equation}\label{eq:6d_truncation_ansatz}
\begin{split}
ds_6^2
={}&e^{5v/2}\left[
e^{-7\chi}ds_4^2
+\frac{e^{2\chi-2\sigma}}{g^2}
\left(
\frac{x^2}{K}\,dx^2
+\frac{K}{x^3}e^{14\sigma-10u}
\left(d\psi-g\mathcal B_{(1)}\right)^2
\right)
\right]\,,\\
\mathcal A_{(1)}
={}&-\frac{2}{g}\,e^{14\sigma-10u}
\left(d\psi-g\mathcal B_{(1)}\right)\,,\\
e^{10u}
={}&\frac{K+4x^4e^{14\sigma}}{x^3}\,,
\qquad
e^v=2\sqrt{x}\,e^{\chi-\sigma+u}\,,
\end{split}
\end{equation}
which, together with \eqref{eq:8d_truncation_ansatz}, gives the corresponding truncation ansatz in $D=8$.

\subsection{Solutions in $D= 4$}\label{sec:4d_solutions}

Following section \ref{sec:6d_solutions}, we will construct a twisted two-sphere solution and a spindle solution of the four-dimensional theory \eqref{eq:d4_reduced_action}. The gauge field $\mathcal{B}_{(1)}$ in the four-dimensional theory gives rise to a further fibration of the double-spindle geometry upon uplifting to $D=8$. In both cases we will find that the nine-dimensional links of the cones in the eleven-dimensional uplifts are again locally Sasaki--Einstein.

\subsubsection{The twisted $S^2$ solution}\label{sec:4d_twist_s2_solution}
Identifying the appropriately normalised gauge connection with the spin connection on the two-sphere as in section \ref{sec:6d_twist_s2_solution}, we obtain the twisted $S^2$ solution
\begin{equation}
\begin{split}
&ds_4^2=e^{7\chi}\left[-dt^2+d\rho^2+\frac{\rho^2}{10}ds^2(S^2)\right]\,,\\
&\mathcal B_{(1)}=\frac{1}{4g}\omega_{(1)}\,,\\
&\sigma=\frac1{14}\log\frac45\,,\quad
e^\chi=g\left(\frac45\right)^{4/7}\rho \,.
\end{split}
\end{equation}
The $D=11$ uplifted solution is given by
\begin{equation}\label{eq:d_11_single_twist_s2_with_spindle_solution} 
\begin{split}
&ds_{11}^2= -dt^2+d\rho^2\\
&+\rho^2\left[ \frac{1}{10}ds^2(S^2)+\frac{4}{5}\left(
\frac{x^2}{K}\,dx^2+4x\,ds_T^2+\frac{4K}{x^2}\eta^2\right) +\frac{16}{25}\left[4x\eta - d\psi+\frac{1}{4}\omega_{(1)}\right]^2 \right]\,.
\end{split}
\end{equation}
As for the solutions in six dimensions, the metric of the link can be written in the canonical Sasaki--Einstein form. In particular, we have
\begin{equation}
\begin{split}
&g_B =\frac{1}{10}ds^2(S^2)+\frac{4}{5}\left(
\frac{x^2}{K}\,dx^2+4x\,ds_T^2+\frac{4K}{x^2}\eta^2\right) \,,\\
&J_B = \frac{8}{5}dx\wedge \eta + \frac{16x}{5}J_T + \frac{1}{10}\vol(S^2)\,,\\
 &\eta_9 = \frac{16x}{5}\eta - \frac{4}{5}d\psi+\frac{1}{5}\omega_{(1)}\,.
\end{split}
\end{equation}
with $\operatorname{Ric}(g_B)=10g_B$ and $d\eta_9=2J_B$. The associated ten-dimensional cone is thus locally Ricci-flat K\"ahler. The resulting nine-dimensional Sasaki--Einstein metric
can again be understood within the construction of
\cite{Gauntlett:2004hh}, in this case by extending the
six-dimensional transverse K\"ahler--Einstein geometry
of the double-spindle solution through the inclusion
of an additional two-sphere.

The magnetic flux of the four-dimensional gauge field is
\begin{equation}\label{eq:d4_sphere_flux}
\frac{2g}{\pi}\int_{S^2}\mathcal G_{(2)}=2\,.
\end{equation}
As can be seen from \eqref{eq:6d_truncation_ansatz}, the gauge field fibres the middle spindle over the two-sphere via $d\psi-g\mathcal B_{(1)}$. With $\widetilde\Omega_{(1)}=(2\pi/\Delta\psi)(d\psi-g\mathcal B_{(1)})$, we require
\begin{equation}\label{eq:d4_sphere_conditions}
\frac{1}{2\pi}\int_{S^2}d\widetilde\Omega_{(1)}=-\frac{\pi}{\Delta\psi}\in\mathbb Z\,.
\end{equation}
As in the six-dimensional twisted two-sphere construction, this integrality condition cannot be satisfied for distinct coprime weights of the spindle parametrised by $(x,\psi)$. We similarly regard this solution as a local configuration, but we note again that the obstruction can be circumvented by taking a finite quotient of the original spindle along its azimuthal direction.



\subsubsection{The spindle solution}\label{sec:spindle_spindle_solution_in_4d}
Finally, we consider a spindle in place of the two-sphere. The $D=4$ solution admitting a supersymmetric uplift is given by
\begin{equation}
\begin{split}
&ds_4^2=e^{7\chi}\left[-dt^2+d\rho^2+\rho^2\left(\frac{w^3}{R}dw^2+\frac{R}{Q}d\zeta^2\right)\right]\,,\\
&e^\sigma=\left(\frac{Q}{w^4}\right)^{1/14}\,,\quad e^\chi=g\rho\sqrt{w}\left(\frac{Q}{w^4}\right)^{1/14}\,,\\
&\mathcal B_{(1)}=\frac{2}{g}\left(\frac {s}{Q}-b_0\right)d\zeta \,.
\end{split}
\end{equation}
where
\begin{equation}
\begin{split}
&Q=w^4+s\,,\quad R=4Q-4w^5\,.
\end{split}
\end{equation}
The $D=11$ uplifted solution is
\begin{align}
\begin{split}
ds_{11}^2={}&-dt^2+d\rho^2+\rho^2\left[
\frac{w^3}{R}\,dw^2+\frac{R}{Q}\,d\zeta^2+w\left(
\frac{x^2}{K}\,dx^2+4x\,ds_T^2+\frac{4K}{x^2}\eta^2\right) 
\right.\\
&\left.\qquad\qquad\qquad\qquad
+\frac{Q}{w^3}
\left[4x\eta - d\psi+2\left(\frac{s}{Q}-b_0\right)d\zeta\right]^2
\right]\,.
\end{split}
\end{align}
With the gauge choice $b_0=1$, we can rewrite the metric as
\begin{align}
\begin{split}
ds_{11}^2={}&-dt^2+d\rho^2+\rho^2\left[
\frac{w^3}{R}\,dw^2+w\left(
\frac{x^2}{K}\,dx^2+4x\,ds_T^2+\frac{4K}{x^2}\eta^2\right) 
\right.\\
&\left.\qquad\qquad\qquad\qquad
+\frac{R}{4w^3}
\left(4x\eta - d\psi\right)^2+\left(-2d\zeta + 4xw\eta-wd\psi\right)^2
\right]\,,
\end{split}
\end{align}
Hence we write
\begin{equation}
\begin{split}
&g_B =\frac{w^3}{R}\,dw^2+w\left(
\frac{x^2}{K}\,dx^2+4x\,ds_T^2+\frac{4K}{x^2}\eta^2\right) 
+\frac{R}{4w^3}
\left(4x\eta - d\psi\right)^2 \,,\\
& J_B = 2w dx\wedge \eta + 2x dw\wedge \eta + 4xw J_T -\frac{1}{2} dw\wedge d\psi\,,\\
&\eta_9 = -2d\zeta + 4xw\eta-wd\psi\,.
\end{split}
\end{equation}
Together with $\operatorname{Ric}(g_B)=10g_B$, this establishes Ricci-flatness of the ten-dimensional cone and local eleven-dimensional supersymmetry. The nine-dimensional Sasaki--Einstein metric appearing in the eleven-dimensional uplift constitutes a further iteration of the local geometric construction of \cite{Gauntlett:2004hh}. In this case, the six-dimensional transverse K\"ahler--Einstein metric associated with the double-spindle solution provides
the base for the construction of a nine-dimensional Sasaki--Einstein space, whose metric cone is consequently a Calabi--Yau five-fold. While the underlying local Sasaki--Einstein construction
is known, our approach reveals its relation to a
configuration of D6-branes wrapping a six-dimensional
orbifold realised through successive non-trivial fibrations of three spindles. The solution thus provides a further extension of the wrapped D6-brane interpretation of Sasaki--Einstein cones initiated in
\cite{Ferrero:2024vmz}.

We now consider the conditions on the coordinates $(w,\zeta)$ and the parameter $s$ such that the metric parametrises a spindle. On $w>0$, the polynomial function $R$ attains a maximum at $w=4/5$. It has two distinct positive roots bounding a region with $R>0$ when
\begin{equation}
\begin{split}
-\frac{256}{3125}<s<0\,,\quad
0<w_{-}<\frac{4}{5}<w_+\,,
\end{split}
\end{equation}
where the polynomial function $Q$ is also positive on the interval $[w_-,w_+]$. Now we study the behaviour of the metric near $w_\pm$ to leading order. By taking $w\rightarrow w_\pm +\frac{R'(w_\pm)}{4w_\pm^3} s_\pm^2$, the leading metric becomes \(ds_\pm^2+\kappa_\pm^2s_\pm^2d\zeta^2\), where
\begin{equation}
\begin{split}
\kappa_-=\frac{8}{w_-}-10\,,\quad
\kappa_+=10-\frac{8}{w_+}\,.
\end{split}
\end{equation}
The two orbifold cone angles \(2\pi/l_\pm\), with $l_\pm$ coprime positive integers, require a common period
\begin{equation}
\begin{split}
\Delta\zeta=\frac{2\pi}{l_-\kappa_-} =\frac{2\pi}{l_+\kappa_+}\,.
\end{split}
\end{equation}
Therefore the magnetic flux through the spindle is given by
\begin{equation}
\begin{split}
\frac{2g}{\pi}\int \mathcal{G}_{(2)} = \frac{l_++l_-}{l_+l_-}\,,
\end{split}
\end{equation}
which shows that this four-dimensional spindle solution belongs to the twist class. Using the canonically normalised connection $\widetilde\Omega_{(1)}$ introduced for the sphere, the fibration condition is
\begin{equation}
\frac{1}{2\pi}\int_\Sigma d\widetilde\Omega_{(1)}
=-\frac{\pi}{2\Delta\psi}\frac{l_-+l_+}{l_-l_+}
=\frac{\widetilde t}{l_-l_+}\,,
\end{equation}
where $\Sigma=\mathbb{WCP}^1_{[l_-,l_+]}$, and hence $\widetilde t=-\pi(l_-+l_+)/(2\Delta\psi)\in\mathbb Z$.

Using \eqref{eq:6d_truncation_ansatz} and \eqref{eq:8d_truncation_ansatz}, we obtain a local supersymmetric $\mathbb{R}^{1,0}\times \mathbb{R}^{+}\times\Sigma_1\ltimes\Sigma_2\ltimes\Sigma_3$ solution within the $D=8$ $SU(2)$-gauged supergravity. Using the circle reduction \eqref{eq:d6_susy_iia_uplift}, the corresponding supersymmetric Type IIA configuration describes D6-branes wrapping a six-dimensional orbifold given by the iterated spindle fibration, while its eleven-dimensional uplift is purely geometrical. From the toric geometry perspective, the triple-spindle construction has six degeneration loci and eight candidate fixed points of the $U(1)^3$ action. This degeneration structure suggests a six-dimensional toric orbifold whose associated moment polytope, if such a global toric description exists, has the combinatorial structure of a hexahedron. In analogy with the quadrilateral solutions constructed in \cite{Faedo:2024upq}, the existence of the triple-spindle solution suggests the possibility of constructing more general supersymmetric ``hexahedral'' solutions associated with six-dimensional toric orbifolds. Such solutions provide a natural generalisation of the geometries considered here, allowing for more general toric data beyond those arising from iterated spindle fibrations.

\section{Discussion}\label{conclusion}

In this work we have constructed supergravity backgrounds associated with NS5-branes and D6-branes wrapped on higher-dimensional orbifolds. For the NS5-branes, we obtained a consistent truncation of the seven-dimensional theory on a spindle to five dimensions, within which we constructed supersymmetric solutions describing a spindle fibred over either a two-sphere or another spindle. For the D6-branes, we exploited the Sasaki–Einstein structure of the eleven-dimensional uplift of the original spindle solution to construct successive consistent truncations to six and four dimensions. The resulting solutions include configurations describing a spindle fibred over another spindle, as well as an iterated fibration of three spindles. Their eleven-dimensional uplifts are locally products of Minkowski space and Ricci-flat Kähler cones over seven- and nine-dimensional Sasaki–Einstein spaces, and admit a supersymmetric Type IIA interpretation. We leave a detailed analysis of the global properties of these solutions, as well as the fermionic uplift of the five-dimensional theory, to future work. These solutions complement the constructions for D4- and M5-branes wrapped on four-dimensional orbifolds \cite{Cheung:2022ilc, Couzens:2022lvg, Faedo:2022rqx, Faedo:2024upq,Conti:2025rfd,Conti:2026row} and extend the study of wrapped orbifolds to non-conformal NS5- and D6-brane systems.

The quadrilateral and weighted projective space constructions of \cite{Faedo:2024upq,Conti:2025rfd,Conti:2026row} suggest that further orbifold solutions may be accessible in the \(D=7\) \(ISO(4)\)-gauged and \(D=8\) \(SU(2)\)-gauged theories. In particular, weighted projective spaces such as \(\mathbb{WCP}^2\) and \(\mathbb{WCP}^3\) give natural compactification geometries to investigate in the appropriate dimensions. The triple-spindle solution also suggests looking for more general six-dimensional toric orbifolds with the combinatorics of a hexahedron. If their purely metric eleven-dimensional uplifts again take the form of Ricci-flat K\"ahler cones, such solutions could yield new explicit Sasaki--Einstein metrics. In addition, the D6-brane constructions have a simple interpretation in eleven dimensions. With \(G_{(4)}=0\), their uplifts are products of flat spacetime with Ricci-flat K\"ahler cones. The iterative nature of the construction is particularly useful: the Sasaki--Einstein geometry obtained from a solution of the six-dimensional theory itself supplies the data for a further consistent truncation to four dimensions. Our construction also makes it natural to ask whether some of these geometries can be deformed to support electric four-form flux and a warped $AdS$ factor. The eight-dimensional cones provide a starting point for comparison with supersymmetric $AdS_4$ solutions obtained either through Sasaki--Einstein truncations \cite{Gauntlett:2009zw} or direct classification in eleven dimensions \cite{Gabella:2012rc}. It would also be very interesting to identify the flux modes needed to describe such deformations in the \(D=8\) theory. For the triple-spindle solution, a specific question is whether its fibration can be retained in an electrically supported $AdS_2 \times Y_9$ background of Gauntlett--Kim type \cite{Gauntlett:2007ts}. This raises the question of whether such solutions can be deformed to obtain new Gauntlett--Kim backgrounds, which we will answer affirmatively in forthcoming work.

Finally, it would be useful to understand how the twists and orbifold data enter the lower-dimensional non-conformal theories \cite{Itzhaki:1998dd,Aharony:1998ub,Jevicki:1998yr,Jevicki:1998ub,Boonstra:1998mp,Kanitscheider:2008kd,Biggs:2023sqw,Bobev:2025idz,Bobev:2026kld,Conti:2026xem} associated with these brane compactifications. The solutions presented here give examples against which a broader classification of supersymmetric non-conformal backgrounds could be tested.

\subsection*{Acknowledgements}
This work originated from a weekend conversation between the two authors in October 2026. We initially developed the truncation ansatz in \eqref{eq:ns5_truncation_ansatz} without including the second gauge field $B_{(1)}$, and our own calculations suggested that the truncated equations of motion cannot form a closed and consistent system. We then guided the ChatGPT Sol model to validate our calculations, and subsequently the AI model suggested to simply introduce $B_{(1)}$ in \eqref{eq:ns5_truncation_ansatz} to ensure a consistent truncation. From then on, we used the AI model to help derive and validate the results in both sections \ref{sec:ns5_branes_wrapped_on_four_dimensional_orbifolds} and \ref{sec:d6_branes_wrapped_on_higher_dimensional_orbifolds}. The authors take full responsibility for the correctness of the results.


\addcontentsline{toc}{section}{References}

\begin{thebibliography}{99}


\bibitem{Maldacena:2000mw}
J.~M.~Maldacena and C.~Nunez,
``Supergravity description of field theories on curved manifolds and a no go theorem,''
Int. J. Mod. Phys. A \textbf{16} (2001), 822-855
doi:10.1142/S0217751X01003937
[arXiv:hep-th/0007018 [hep-th]].

\bibitem{Maldacena:2000yy}
J.~M.~Maldacena and C.~Nunez,
``Towards the large N limit of pure N=1 superYang-Mills,''
Phys. Rev. Lett. \textbf{86} (2001), 588-591
doi:10.1103/PhysRevLett.86.588
[arXiv:hep-th/0008001 [hep-th]].


\bibitem{Witten:1988ze}
E.~Witten,
``Topological Quantum Field Theory,''
Commun. Math. Phys. \textbf{117} (1988), 353
doi:10.1007/BF01223371

\bibitem{Bershadsky:1995qy}
M.~Bershadsky, C.~Vafa and V.~Sadov,
``D-branes and topological field theories,''
Nucl. Phys. B \textbf{463} (1996), 420-434
doi:10.1016/0550-3213(96)00026-0
[arXiv:hep-th/9511222 [hep-th]].



\bibitem{Gauntlett:2001ps}
J.~P.~Gauntlett, N.~Kim, D.~Martelli and D.~Waldram,
``Wrapped five-branes and N=2 superYang-Mills theory,''
Phys. Rev. D \textbf{64} (2001), 106008
doi:10.1103/PhysRevD.64.106008
[arXiv:hep-th/0106117 [hep-th]].
    
\bibitem{Bigazzi:2001aj}
F.~Bigazzi, A.~L.~Cotrone and A.~Zaffaroni,
``N=2 gauge theories from wrapped five-branes,''
Phys. Lett. B \textbf{519} (2001), 269-276
doi:10.1016/S0370-2693(01)01100-5
[arXiv:hep-th/0106160 [hep-th]].

\bibitem{Gauntlett:2001ur}
J.~P.~Gauntlett, N.~Kim, D.~Martelli and D.~Waldram,
``Five-branes wrapped on SLAG three cycles and related geometry,''
JHEP \textbf{11} (2001), 018
doi:10.1088/1126-6708/2001/11/018
[arXiv:hep-th/0110034 [hep-th]].

\bibitem{Brinne:2000fh}
B.~Brinne, A.~Fayyazuddin, S.~Mukhopadhyay and D.~J.~Smith,
``Supergravity M5-branes wrapped on Riemann surfaces and their QFT duals,''
JHEP \textbf{12} (2000), 013
doi:10.1088/1126-6708/2000/12/013
[arXiv:hep-th/0009047 [hep-th]].

\bibitem{Acharya:2000mu}
B.~S.~Acharya, J.~P.~Gauntlett and N.~Kim,
``Five-branes wrapped on associative three cycles,''
Phys. Rev. D \textbf{63} (2001), 106003
doi:10.1103/PhysRevD.63.106003
[arXiv:hep-th/0011190 [hep-th]].

\bibitem{Gauntlett:2000ng}
J.~P.~Gauntlett, N.~Kim and D.~Waldram,
``M Five-branes wrapped on supersymmetric cycles,''
Phys. Rev. D \textbf{63} (2001), 126001
doi:10.1103/PhysRevD.63.126001
[arXiv:hep-th/0012195 [hep-th]].

\bibitem{Nieder:2000kc}
H.~Nieder and Y.~Oz,
``Supergravity and D-branes wrapping special Lagrangian cycles,''
JHEP \textbf{03} (2001), 008
doi:10.1088/1126-6708/2001/03/008
[arXiv:hep-th/0011288 [hep-th]].

\bibitem{Gauntlett:2001jj}
J.~P.~Gauntlett and N.~Kim,
``M five-branes wrapped on supersymmetric cycles. 2.,''
Phys. Rev. D \textbf{65} (2002), 086003
doi:10.1103/PhysRevD.65.086003
[arXiv:hep-th/0109039 [hep-th]].

\bibitem{Edelstein:2001pu}
J.~D.~Edelstein and C.~Nunez,
``D6-branes and M theory geometrical transitions from gauged supergravity,''
JHEP \textbf{04} (2001), 028
doi:10.1088/1126-6708/2001/04/028
[arXiv:hep-th/0103167 [hep-th]].

\bibitem{Nunez:2001pt}
C.~Nunez, I.~Y.~Park, M.~Schvellinger and T.~A.~Tran,
``Supergravity duals of gauge theories from F(4) gauged supergravity in six-dimensions,''
JHEP \textbf{04} (2001), 025
doi:10.1088/1126-6708/2001/04/025
[arXiv:hep-th/0103080 [hep-th]].

\bibitem{Gomis:2001vg}
J.~Gomis and T.~Mateos,
``D6 branes wrapping Kahler four cycles,''
Phys. Lett. B \textbf{524} (2002), 170-176
doi:10.1016/S0370-2693(01)01389-2
[arXiv:hep-th/0108080 [hep-th]].

\bibitem{Edelstein:2002xx}
J.~D.~Edelstein, A.~Paredes and A.~V.~Ramallo,
``Wrapped branes with fluxes in 8-d gauged supergravity,''
JHEP \textbf{12} (2002), 075
doi:10.1088/1126-6708/2002/12/075
[arXiv:hep-th/0207127 [hep-th]].

\bibitem{Hernandez:2001bh}
R.~Hernandez,
``Branes wrapped on coassociative cycles,''
Phys. Lett. B \textbf{521} (2001), 371-375
doi:10.1016/S0370-2693(01)01219-9
[arXiv:hep-th/0106055 [hep-th]].

\bibitem{Brugues:2002ff}
J.~Brugues, J.~Gomis, T.~Mateos and T.~Ramirez,
``Supergravity duals of noncommutative wrapped D6 branes and supersymmetry without supersymmetry,''
JHEP \textbf{10}, 016 (2002)
doi:10.1088/1126-6708/2002/10/016
[arXiv:hep-th/0207091 [hep-th]].

\bibitem{Schvellinger:2001ib}
M.~Schvellinger and T.~A.~Tran,
``Supergravity duals of gauge field theories from SU(2) x U(1) gauged supergravity in five-dimensions,''
JHEP \textbf{06} (2001), 025
doi:10.1088/1126-6708/2001/06/025
[arXiv:hep-th/0105019 [hep-th]].

\bibitem{Naka:2002jz}
M.~Naka,
``Various wrapped branes from gauged supergravities,''
[arXiv:hep-th/0206141 [hep-th]].

\bibitem{Gauntlett:2001qs}
J.~P.~Gauntlett, N.~Kim, S.~Pakis and D.~Waldram,
``Membranes wrapped on holomorphic curves,''
Phys. Rev. D \textbf{65} (2002), 026003
doi:10.1103/PhysRevD.65.026003
[arXiv:hep-th/0105250 [hep-th]].

\bibitem{Hernandez:2003qe}
R.~Hernandez and K.~Sfetsos,
``Supersymmetric quantum mechanics from wrapped branes,''
Phys. Lett. B \textbf{582} (2004), 102-112
doi:10.1016/j.physletb.2003.12.025
[arXiv:hep-th/0309147 [hep-th]].

\bibitem{Bah:2011vv}
I.~Bah, C.~Beem, N.~Bobev and B.~Wecht,
``AdS/CFT Dual Pairs from M5-Branes on Riemann Surfaces,''
Phys. Rev. D \textbf{85} (2012), 121901
doi:10.1103/PhysRevD.85.121901
[arXiv:1112.5487 [hep-th]].

\bibitem{Anderson:2011cz}
M.~T.~Anderson, C.~Beem, N.~Bobev and L.~Rastelli,
Commun. Math. Phys. \textbf{318} (2013), 429-471
doi:10.1007/s00220-013-1675-4
[arXiv:1109.3724 [hep-th]].

\bibitem{Benini:2013cda}
F.~Benini and N.~Bobev,
``Two-dimensional SCFTs from wrapped branes and c-extremization,''
JHEP \textbf{06} (2013), 005
doi:10.1007/JHEP06(2013)005
[arXiv:1302.4451 [hep-th]].

\bibitem{Suh:2018tul}
M.~Suh,
``Supersymmetric AdS$_{6}$ black holes from F(4) gauged supergravity,''
JHEP \textbf{01} (2019), 035
doi:10.1007/JHEP01(2019)035
[arXiv:1809.03517 [hep-th]].

\bibitem{Kim:2019fsg}
N.~Kim and M.~Shim,
``Wrapped Brane Solutions in Romans $F(4)$ Gauged Supergravity,''
Nucl. Phys. B \textbf{951} (2020), 114882
doi:10.1016/j.nuclphysb.2019.114882
[arXiv:1909.01534 [hep-th]].


\bibitem{Ferrero:2020laf}
P.~Ferrero, J.~P.~Gauntlett, J.~M.~P{\'e}rez Ipi{\~n}a, D.~Martelli and J.~Sparks,
``D3-Branes Wrapped on a Spindle,''
Phys. Rev. Lett. \textbf{126} (2021) no.11, 111601
doi:10.1103/PhysRevLett.126.111601
[arXiv:2011.10579 [hep-th]].

\bibitem{Ferrero:2020twa}
P.~Ferrero, J.~P.~Gauntlett, J.~M.~P.~Ipi{\~n}a, D.~Martelli and J.~Sparks,
``Accelerating black holes and spinning spindles,''
Phys. Rev. D \textbf{104} (2021) no.4, 046007
doi:10.1103/PhysRevD.104.046007
[arXiv:2012.08530 [hep-th]].

\bibitem{Boido:2021szx}
A.~Boido, J.~M.~P.~Ipi{\~n}a and J.~Sparks,
``Twisted D3-brane and M5-brane compactifications from multi-charge spindles,''
JHEP \textbf{07} (2021), 222
doi:10.1007/JHEP07(2021)222
[arXiv:2104.13287 [hep-th]].

\bibitem{Ferrero:2021wvk}
P.~Ferrero, J.~P.~Gauntlett, D.~Martelli and J.~Sparks,
``M5-branes wrapped on a spindle,''
JHEP \textbf{11} (2021), 002
doi:10.1007/JHEP11(2021)002
[arXiv:2105.13344 [hep-th]].

\bibitem{Hosseini:2021fge}
S.~M.~Hosseini, K.~Hristov and A.~Zaffaroni,
``Rotating multi-charge spindles and their microstates,''
JHEP \textbf{07} (2021), 182
doi:10.1007/JHEP07(2021)182
[arXiv:2104.11249 [hep-th]].

\bibitem{Arav:2022lzo}
I.~Arav, J.~P.~Gauntlett, M.~M.~Roberts and C.~Rosen,
``Leigh-Strassler compactified on a spindle,''
JHEP \textbf{10} (2022), 067
doi:10.1007/JHEP10(2022)067
[arXiv:2207.06427 [hep-th]].

\bibitem{Couzens:2021rlk}
C.~Couzens, K.~Stemerdink and D.~van de Heisteeg,
``M2-branes on discs and multi-charged spindles,''
JHEP \textbf{04} (2022), 107
doi:10.1007/JHEP04(2022)107
[arXiv:2110.00571 [hep-th]].

\bibitem{Faedo:2021nub}
F.~Faedo and D.~Martelli,
``D4-branes wrapped on a spindle,''
JHEP \textbf{02} (2022), 101
doi:10.1007/JHEP02(2022)101
[arXiv:2111.13660 [hep-th]].

\bibitem{Ferrero:2021etw}
P.~Ferrero, J.~P.~Gauntlett and J.~Sparks,
``Supersymmetric spindles,''
JHEP \textbf{01} (2022), 102
doi:10.1007/JHEP01(2022)102
[arXiv:2112.01543 [hep-th]].

\bibitem{Ferrero:2021ovq}
P.~Ferrero, M.~Inglese, D.~Martelli and J.~Sparks,
``Multicharge accelerating black holes and spinning spindles,''
Phys. Rev. D \textbf{105} (2022) no.12, 126001
doi:10.1103/PhysRevD.105.126001
[arXiv:2109.14625 [hep-th]].

\bibitem{Giri:2021xta}
S.~Giri,
``Black holes with spindles at the horizon,''
JHEP \textbf{06} (2022), 145
doi:10.1007/JHEP06(2022)145
[arXiv:2112.04431 [hep-th]].

\bibitem{Cheung:2022wpg}
K.~C.~M.~Cheung and R.~Leung,
``Type IIA embeddings of D = 5 minimal gauged supergravity via non-Abelian T-duality,''
JHEP \textbf{06} (2022), 051
doi:10.1007/JHEP06(2022)051
[arXiv:2203.15114 [hep-th]].

\bibitem{Couzens:2022aki}
C.~Couzens, N.~T.~Macpherson and A.~Passias,
``A plethora of Type IIA embeddings for d = 5 minimal supergravity,''
JHEP \textbf{01} (2023), 047
doi:10.1007/JHEP01(2023)047
[arXiv:2209.15540 [hep-th]].

\bibitem{Amariti:2023mpg}
A.~Amariti, N.~Petri and A.~Segati,
``T$^{1,1}$ truncation on the spindle,''
JHEP \textbf{07} (2023), 087
doi:10.1007/JHEP07(2023)087
[arXiv:2304.03663 [hep-th]].

\bibitem{Hristov:2023rel}
K.~Hristov and M.~Suh,
``Spindle black holes in AdS$_{4} \times$ SE$_{7}$,''
JHEP \textbf{10} (2023), 141
doi:10.1007/JHEP10(2023)141
[arXiv:2307.10378 [hep-th]].

\bibitem{Amariti:2023gcx}
A.~Amariti, S.~Mancani, D.~Morgante, N.~Petri and A.~Segati,
``BBBW on the spindle,''
SciPost Phys. \textbf{17} (2024) no.6, 154
doi:10.21468/SciPostPhys.17.6.154
[arXiv:2309.11362 [hep-th]].

\bibitem{Macpherson:2024frt}
N.~T.~Macpherson, P.~Merrikin and C.~Nunez,
``Marginally deformed AdS$_{5}$/CFT$_{4}$ and spindle-like orbifolds,''
JHEP \textbf{07} (2024), 042
doi:10.1007/JHEP07(2024)042
[arXiv:2403.02380 [hep-th]].

\bibitem{Bomans:2024mrf}
P.~Bomans and C.~Couzens,
``On the class $ \mathcal{S} $ origin of spindle solutions,''
JHEP \textbf{10} (2024), 036
doi:10.1007/JHEP10(2024)036
[arXiv:2404.08083 [hep-th]].

\bibitem{Suh:2022pkg}
M.~Suh,
``Spindle black holes and mass-deformed ABJM,''
JHEP \textbf{05} (2024), 267
doi:10.1007/JHEP05(2024)267
[arXiv:2211.11782 [hep-th]].

\bibitem{Boisvert:2024jrl}
M.~Boisvert and P.~Ferrero,
``A story of non-conformal branes: spindles, disks, circles and black holes,''
JHEP \textbf{06} (2024), 013
doi:10.1007/JHEP06(2024)013
[arXiv:2403.03989 [hep-th]].

\bibitem{Ferrero:2024vmz}
P.~Ferrero,
``D6 branes wrapped on a spindle and Y$^{p,q}$ manifolds,''
JHEP \textbf{05} (2024), 182
doi:10.1007/JHEP05(2024)182
[arXiv:2403.03988 [hep-th]].

\bibitem{Arav:2025jee}
I.~Arav, J.~P.~Gauntlett, M.~M.~Roberts and C.~Rosen,
``Spindle solutions, hyperscalars and smooth uplifts,''
JHEP \textbf{06} (2026), 010
doi:10.1007/JHEP06(2026)010
[arXiv:2511.01964 [hep-th]].

\bibitem{Arav:2026unc}
I.~Arav, J.~P.~Gauntlett, J.~Park, M.~M.~Roberts and C.~Rosen,
``Spindle solutions with hyperscalars in D = 4 gauged supergravity,''
JHEP \textbf{10} (2026), 214
doi:10.1007/JHEP10(2026)214
[arXiv:2605.04140 [hep-th]].

\bibitem{Bah:2021mzw}
I.~Bah, F.~Bonetti, R.~Minasian and E.~Nardoni,
``Holographic Duals of Argyres-Douglas Theories,''
Phys. Rev. Lett. \textbf{127} (2021) no.21, 211601
doi:10.1103/PhysRevLett.127.211601
[arXiv:2105.11567 [hep-th]].

\bibitem{Bomans:2023ouw}
P.~Bomans, C.~Couzens, Y.~Lee and S.~Ning,
``Symmetry breaking and consistent truncations from M5-branes wrapping a disc,''
JHEP \textbf{01} (2024), 088
doi:10.1007/JHEP01(2024)088
[arXiv:2308.08616 [hep-th]].

\bibitem{Cheung:2022ilc}
K.~C.~M.~Cheung, J.~H.~T.~Fry, J.~P.~Gauntlett and J.~Sparks,
``M5-branes wrapped on four-dimensional orbifolds,''
JHEP \textbf{08} (2022), 082
doi:10.1007/JHEP08(2022)082
[arXiv:2204.02990 [hep-th]].

\bibitem{Couzens:2022lvg}
C.~Couzens, H.~Kim, N.~Kim, Y.~Lee and M.~Suh,
``D4-branes wrapped on four-dimensional orbifolds through consistent truncation,''
JHEP \textbf{02} (2023), 025
doi:10.1007/JHEP02(2023)025
[arXiv:2210.15695 [hep-th]].

\bibitem{Faedo:2022rqx}
F.~Faedo, A.~Fontanarossa and D.~Martelli,
``Branes wrapped on orbifolds and their gravitational blocks,''
Lett. Math. Phys. \textbf{113} (2023) no.3, 51
doi:10.1007/s11005-023-01671-1
[arXiv:2210.16128 [hep-th]].

\bibitem{Faedo:2024upq}
F.~Faedo, A.~Fontanarossa and D.~Martelli,
``Branes wrapped on quadrilaterals,''
Lett. Math. Phys. \textbf{115} (2025) no.2, 26
doi:10.1007/s11005-025-01916-1
[arXiv:2402.08724 [hep-th]].

\bibitem{Conti:2025rfd}
A.~Conti and N.~T.~Macpherson,
``Supersymmetric {\ensuremath{\mathbb{W}}}{\ensuremath{\mathbb{C}}}{\ensuremath{\mathbb{P}}}$^{n}$, AdS near horizons and orbifolds,''
JHEP \textbf{05} (2026), 213
doi:10.1007/JHEP05(2026)213
[arXiv:2511.19624 [hep-th]].

\bibitem{Conti:2026row}
A.~Conti, N.~T.~Macpherson and D.~d.~Almazan,
``M5 branes wrapping $\mathbb{WCP}^2$ and spindles fibred over constant curvature Riemann surfaces,''
[arXiv:2606.30812 [hep-th]].


\bibitem{Kim:2005ez}
N.~Kim,
``AdS(3) solutions of IIB supergravity from D3-branes,''
JHEP \textbf{01} (2006), 094
doi:10.1088/1126-6708/2006/01/094
[arXiv:hep-th/0511029 [hep-th]].

\bibitem{Kim:2006qu}
N.~Kim and J.~D.~Park,
``Comments on AdS(2) solutions of D=11 supergravity,''
JHEP \textbf{09} (2006), 041
doi:10.1088/1126-6708/2006/09/041
[arXiv:hep-th/0607093 [hep-th]].

\bibitem{Gauntlett:2007ts}
J.~P.~Gauntlett and N.~Kim,
``Geometries with Killing Spinors and Supersymmetric AdS Solutions,''
Commun. Math. Phys. \textbf{284} (2008), 897-918
doi:10.1007/s00220-008-0575-5
[arXiv:0710.2590 [hep-th]].


\bibitem{Boido:2022iye}
A.~Boido, J.~P.~Gauntlett, D.~Martelli and J.~Sparks,
``Entropy Functions For Accelerating Black Holes,''
Phys. Rev. Lett. \textbf{130} (2023) no.9, 091603
doi:10.1103/PhysRevLett.130.091603
[arXiv:2210.16069 [hep-th]].

\bibitem{Boido:2022mbe}
A.~Boido, J.~P.~Gauntlett, D.~Martelli and J.~Sparks,
``Gravitational Blocks, Spindles and GK Geometry,''
Commun. Math. Phys. \textbf{403} (2023) no.2, 917-1003
doi:10.1007/s00220-023-04812-8
[arXiv:2211.02662 [hep-th]].

\bibitem{BenettiGenolini:2023kxp}
P.~Benetti Genolini, J.~P.~Gauntlett and J.~Sparks,
``Equivariant Localization in Supergravity,''
Phys. Rev. Lett. \textbf{131} (2023) no.12, 121602
doi:10.1103/PhysRevLett.131.121602
[arXiv:2306.03868 [hep-th]].

\bibitem{BenettiGenolini:2023ndb}
P.~Benetti Genolini, J.~P.~Gauntlett and J.~Sparks,
``Equivariant localization for AdS/CFT,''
JHEP \textbf{02} (2024), 015
doi:10.1007/JHEP02(2024)015
[arXiv:2308.11701 [hep-th]].

\bibitem{Martelli:2023oqk}
D.~Martelli and A.~Zaffaroni,
``Equivariant localization and holography,''
Lett. Math. Phys. \textbf{114} (2024) no.1, 15
doi:10.1007/s11005-023-01752-1
[arXiv:2306.03891 [hep-th]].

\bibitem{Gauntlett:2004yd}
J.~P.~Gauntlett, D.~Martelli, J.~Sparks and D.~Waldram,
``Sasaki-Einstein metrics on S**2 x S**3,''
Adv. Theor. Math. Phys. \textbf{8} (2004) no.4, 711-734
doi:10.4310/ATMP.2004.v8.n4.a3
[arXiv:hep-th/0403002 [hep-th]].

\bibitem{Gauntlett:2004hh}
J.~P.~Gauntlett, D.~Martelli, J.~F.~Sparks and D.~Waldram,
``A New infinite class of Sasaki-Einstein manifolds,''
Adv. Theor. Math. Phys. \textbf{8} (2004) no.6, 987-1000
doi:10.4310/ATMP.2004.v8.n6.a3
[arXiv:hep-th/0403038 [hep-th]].


\bibitem{Cvetic:2000ah}
M.~Cvetic, H.~Lu, C.~N.~Pope, A.~Sadrzadeh and T.~A.~Tran,
``S**3 and S**4 reductions of type IIA supergravity,''
Nucl. Phys. B \textbf{590}, 233-251 (2000)
doi:10.1016/S0550-3213(00)00466-1
[arXiv:hep-th/0005137 [hep-th]].

\bibitem{Cheung:2021igt}
K.~C.~M.~Cheung and R.~Leung,
``Wrapped NS5-branes, consistent truncations and In{\"o}n{\"u}-Wigner contractions,''
JHEP \textbf{09}, 052 (2021)
doi:10.1007/JHEP09(2021)052
[arXiv:2106.11318 [hep-th]].


\bibitem{Gunaydin:1984ak}
M.~Gunaydin, G.~Sierra and P.~K.~Townsend,
``Gauging the d = 5 Maxwell-Einstein Supergravity Theories: More on Jordan Algebras,''
Nucl. Phys. B \textbf{253} (1985), 573
doi:10.1016/0550-3213(85)90547-4

\bibitem{Behrndt:1998jd}
K.~Behrndt, M.~Cvetic and W.~A.~Sabra,
``Nonextreme black holes of five-dimensional N=2 AdS supergravity,''
Nucl. Phys. B \textbf{553} (1999), 317-332
doi:10.1016/S0550-3213(99)00243-6
[arXiv:hep-th/9810227 [hep-th]].

\bibitem{Behrndt:1998ns}
K.~Behrndt, A.~H.~Chamseddine and W.~A.~Sabra,
``BPS black holes in N=2 five-dimensional AdS supergravity,''
Phys. Lett. B \textbf{442} (1998), 97-101
doi:10.1016/S0370-2693(98)01208-8
[arXiv:hep-th/9807187 [hep-th]].

\bibitem{Chamseddine:1999xk}
A.~H.~Chamseddine and W.~A.~Sabra,
``Magnetic strings in five-dimensional gauged supergravity theories,''
Phys. Lett. B \textbf{477} (2000), 329-334
doi:10.1016/S0370-2693(00)00178-7
[arXiv:hep-th/9911195 [hep-th]].

\bibitem{BenettiGenolini:2025icr}
P.~Benetti Genolini, J.~P.~Gauntlett, Y.~Jiao, J.~Park and J.~Sparks,
``Equivariant localization for D = 5 gauged supergravity,''
JHEP \textbf{03} (2026), 080
doi:10.1007/JHEP03(2026)080
[arXiv:2508.08207 [hep-th]].


\bibitem{Salam:1984ft}
A.~Salam and E.~Sezgin,
``d=8 supergravity,''
Nucl. Phys. B \textbf{258} (1985), 284-304
doi:10.1016/0550-3213(85)90613-3

\bibitem{Gauntlett:2009zw}
J.~P.~Gauntlett, S.~Kim, O.~Varela and D.~Waldram,
``Consistent supersymmetric Kaluza-Klein truncations with massive modes,''
JHEP \textbf{04} (2009), 102
doi:10.1088/1126-6708/2009/04/102
[arXiv:0901.0676 [hep-th]].

\bibitem{Gabella:2012rc}
M.~Gabella, D.~Martelli, A.~Passias and J.~Sparks,
``${\cal N}=2$ supersymmetric AdS$_{4}$ solutions of M-theory,''
Commun. Math. Phys. \textbf{325} (2014), 487-525
doi:10.1007/s00220-013-1865-0
[arXiv:1207.3082 [hep-th]].


\bibitem{Itzhaki:1998dd}
N.~Itzhaki, J.~M.~Maldacena, J.~Sonnenschein and S.~Yankielowicz,
``Supergravity and the large N limit of theories with sixteen supercharges,''
Phys. Rev. D \textbf{58} (1998), 046004
doi:10.1103/PhysRevD.58.046004
[arXiv:hep-th/9802042 [hep-th]].

\bibitem{Aharony:1998ub}
O.~Aharony, M.~Berkooz, D.~Kutasov and N.~Seiberg,
``Linear dilatons, NS five-branes and holography,''
JHEP \textbf{10}, 004 (1998)
doi:10.1088/1126-6708/1998/10/004
[arXiv:hep-th/9808149 [hep-th]].

\bibitem{Jevicki:1998yr}
A.~Jevicki and T.~Yoneya,
``Space-time uncertainty principle and conformal symmetry in D particle dynamics,''
Nucl. Phys. B \textbf{535} (1998), 335-348
doi:10.1016/S0550-3213(98)00578-1
[arXiv:hep-th/9805069 [hep-th]].

\bibitem{Jevicki:1998ub}
A.~Jevicki, Y.~Kazama and T.~Yoneya,
``Generalized conformal symmetry in D-brane matrix models,''
Phys. Rev. D \textbf{59} (1999), 066001
doi:10.1103/PhysRevD.59.066001
[arXiv:hep-th/9810146 [hep-th]].

\bibitem{Boonstra:1998mp}
H.~J.~Boonstra, K.~Skenderis and P.~K.~Townsend,
``The domain wall / QFT correspondence,''
JHEP \textbf{01} (1999), 003
doi:10.1088/1126-6708/1999/01/003
[arXiv:hep-th/9807137 [hep-th]].

\bibitem{Kanitscheider:2008kd}
I.~Kanitscheider, K.~Skenderis and M.~Taylor,
``Precision holography for non-conformal branes,''
JHEP \textbf{09} (2008), 094
doi:10.1088/1126-6708/2008/09/094
[arXiv:0807.3324 [hep-th]].

\bibitem{Biggs:2023sqw}
A.~Biggs and J.~Maldacena,
``Scaling similarities and quasinormal modes of D0 black hole solutions,''
JHEP \textbf{11} (2023), 155
doi:10.1007/JHEP11(2023)155
[arXiv:2303.09974 [hep-th]].

\bibitem{Bobev:2025idz}
N.~Bobev, G.~Mera {\'A}lvarez and H.~Paul,
``Correlation functions for non-conformal Dp-brane holography,''
JHEP \textbf{07} (2025), 137
doi:10.1007/JHEP07(2025)137
[arXiv:2503.18770 [hep-th]].

\bibitem{Bobev:2026kld}
N.~Bobev, P.~Bomans and F.~F.~Gautason,
``Scale-Covariant Holography,''
[arXiv:2609.38302 [hep-th]].

\bibitem{Conti:2026xem}
A.~Conti, A.~Guarino and R.~Stuardo,
``Scaling similarity and generalised conformal symmetry in D2-brane holography,''
[arXiv:2609.38336 [hep-th]].




\end{thebibliography}
\end{document}